\documentclass[aps,physrev,reprint,superscriptaddress,showkeys]{revtex4-2}

\usepackage{graphicx}
\usepackage{amsmath}
\usepackage{textgreek}
\usepackage{float}
\usepackage[english]{babel}
\usepackage[autostyle, english = american]{csquotes}
\MakeOuterQuote{"}
\begin{document}

\preprint{FERMILAB-PUB-26-0924-TD}

\title{Material parameters governing flux expulsion in niobium SRF cavities: \\Insights from a low RRR cavity}


\author{Katrina Howard}
\email[Contact author: ]{khoward99@uchicago.edu}
\affiliation{Enrico Fermi Institute, Department of Physics, University of Chicago, Chicago, Illinois, USA}

\author{Zuhawn Sung}
\affiliation{Fermi National Accelerator Laboratory, Batavia, Illinois, USA}
\author{Wieslawa Dziedzic-Misiewicz}
\affiliation{Fermi National Accelerator Laboratory, Batavia, Illinois, USA}
\author{Young-Kee Kim}
\affiliation{Enrico Fermi Institute, Department of Physics, University of Chicago, Chicago, Illinois, USA}
\author{Daniel Bafia}
\affiliation{Fermi National Accelerator Laboratory, Batavia, Illinois, USA}

\date{\today}

\begin{abstract}
Superconducting radio-frequency (SRF) cavities are critical components of particle accelerators whose performance relies, in part, on their ability to expel magnetic flux during the superconducting transition. Flux expulsion can be enhanced through high-temperature annealing, although the required temperature depends on the material. In this study, we investigate a cavity with a low residual resistance ratio (RRR), whose poor flux expulsion persists after 1000\,\textdegree C annealing, a treatment shown to improve expulsion in high RRR niobium. By coupling RF measurements with materials characterization performed on samples made from the same sheet, we identify material parameters governing flux expulsion and their relevance to SRF-grade material. We find that a decrease in $\Delta \kappa$ pinning correlates with the decrease in strain and misorientation in the lattice as the crystal orientation shifts toward \{111\} and grain growth intensifies. Through these changes in material parameters, we find that 1200\,\textdegree C annealing our low RRR cavity enables full expulsion alongside a decrease in residual resistance, while maintaining its low BCS resistance, and without compromising its mechanical strength. We use these correlations to develop a diagnostic for a material's flux expulsion efficiency by measuring the preferred crystalline orientation and dominant pinning mechanisms. These results extend beyond low RRR niobium, as the identified parameters could inform vendor specifications, enable evaluation of unfamiliar material batches, and guide heat treatments to improve flux expulsion in existing cavities.
\end{abstract}


\maketitle


\section{Introduction}

The superconducting radio-frequency (SRF) cavity is a critical technology for particle acceleration in high energy physics experiments and applications\,\cite{sergey}. Experimental and theoretical studies of niobium have substantially expanded the performance envelope of SRF cavities, enabling higher quality factors ($\text{Q}_0$) and accelerating gradients ($\text{E}_\text{acc}$)\,\cite{sergey}. SRF research continues to push performance through studies on the mechanisms governing RF surface resistance, flux trapping, and quench fields\,\cite{sergey}. These insights guide surface treatments that tailor superconducting properties to application-specific requirements, reducing accelerator footprint and cost while enabling new scientific applications\,\cite{sergey}.

A key breakthrough that has expanded the limits of performance is the intentional addition of impurities into the niobium surface\,\cite{sergey}. Many studies follow a "clean bulk dirty surface" technique by adding impurities to the surface layer of high purity niobium, such as nitrogen through N-doping to reach record-breaking $\text{Q}_0$'s at moderate $\text{E}_\text{acc}$\,\cite{N,hasannew,Nreview}. The success of intentionally added impurities has drawn deeper questions around how impurities and defects affect cavity behavior. N-doped cavities are found to have a high sensitivity to trapped flux, a metric which quantifies the amount of additional surface resistance per unit of trapped magnetic flux\,\cite{Nreview,danflux, danflux2,jamesflux,jlabflux,mattiaflux}. As a result, efficient flux expulsion has been critical for their implementation in accelerators\,\cite{danflux, danflux2, cooldynamic, kuboflux, mattiaflux, jlabflux, Nreview, jamesflux}.

\begin{figure}[!htb]
   \centering
   \includegraphics*[width=\columnwidth]{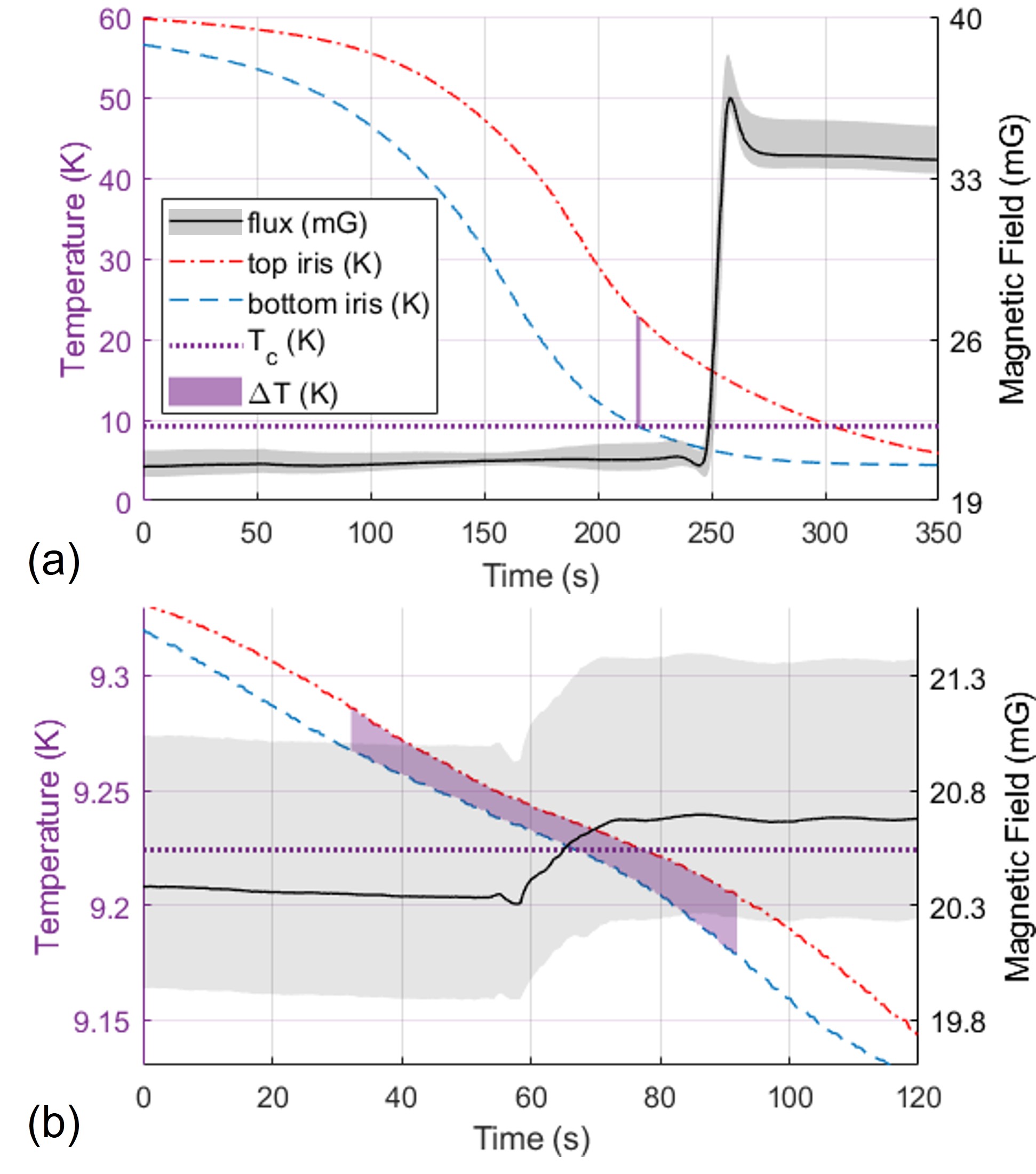}
   \caption{Cooldowns of the low RRR cavity in 20\,mG applied field after 1200\,\textdegree C annealing. The solid line (right axis) is the mean of measurements from 4 fluxgates, and the gray shaded region shows their total range. Dotted/dashed lines correspond to temperatures on the left axis. $\Delta$T shaded region represents the uncertainty of the bottom iris reaching $\text{T}_\text{c}$\,=\,9.22\,$\pm$\,0.04\,K. (a)\,Fast cooldown with large thermal gradient $\Delta\text{T}$\,=\,13.68\,$\pm$\,0.14\,K drives flux expulsion at $\text{B}_\text{SC}/\text{B}_\text{NC}$\,=\,1.64\,$\pm$\,0.05. (b)\,Slow cooldown with minimal gradient $\Delta\text{T}$\,=\,0.015\,$\pm$\,0.004\,K allows flux trapping at $\text{B}_\text{SC}/\text{B}_\text{NC}$\,=\,1.02\,$\pm$\,0.01.\label{fig:cooldowns}}  
\end{figure}

During cavity testing, a so-called "fast" cooldown is typically performed to prevent trapped magnetic flux\,\cite{cooldynamic, danflux, samflux, kuboflux,jlabflux, cooldownspecific,jamesflux}. In this process, there is a large thermal gradient ($\Delta\text{T}$) across the length of the cavity as it crosses through the superconducting transition temperature ($\text{T}_\text{c}$). This allows for a sweeping phase transition to the Meissner state, where the depinning force is stronger than the attraction of the vortices to the pinning sites, and the flux is effectively expelled\,\cite{cooldynamic,kuboflux}. As the cavity transitions to the superconducting state, expulsion of flux from the cavity walls increases the magnetic field outside the cavity, as measured by fluxgate magnetometers located on its equator\,\cite{cooldynamic}. We observe a step change in the magnetic field from B$_{\text{NC}}$ to B$_{\text{SC}}$, as shown in Fig.\,\ref{fig:cooldowns}(a), which corresponds to the level of flux expelled in this phase transition\,\cite{cooldynamic, samflux}. 

Alternatively, if a slow cooldown is performed, the cavity approaches thermal equilibrium while crossing through $\text{T}_\text{c}$, reducing $\Delta$T and weakening the thermal depinning force, allowing for ambient magnetic field to be trapped as vortices in the cavity walls\,\cite{cooldynamic, kuboflux}. If flux is fully trapped, we observe minimal change in the magnetic field, as shown in Fig.\,\ref{fig:cooldowns}(b)\,\cite{samflux}. Oscillation of vortices during RF operation introduces significant dissipation\,\cite{mattia2017, martina2016}. For accelerator application, we require SRF cavities to have a high flux expulsion efficiency, as creating a large thermal gradient on cavities within a cryomodule is difficult\,\cite{lcls2flux}. A high temperature anneal at 900\,\textdegree C or 1000\,\textdegree C has been shown to improve flux expulsion, correlated with grain growth and changes in texture\,\cite{samflux, srf19flux, jlabflux,mg, graingrowth, Khanal, Khanalnew, jamesflux,Umezawa:ipac24}. Materials studies are motivated to connect flux pinning with defects in the crystal structure\,\cite{antoine, microstructure}.

Low purity niobium has been studied previously for the purpose of cost reduction and possible high $\text{Q}_0$ for medium $\text{E}_\text{acc}$ applications\,\cite{mg, jlab, ingot}. There has been limited investigation on flux expulsion behavior of this material previously. Niobium with a low residual resistance ratio (RRR) has a higher concentration of impurities and defects which serve as pinning sites to trap flux\,\cite{jlabflux}. RRR is determined by a combination of impurity content and crystal structure, with high RRR\,$>$\,300 considered as SRF-grade material\,\cite{bieler}. Dhakal \textit{et al.} found similar partial expulsion in cavities with RRR's 60--486 that were annealed at 800\,\textdegree C, but higher temperature annealing was not investigated for the possibility of improvement\,\cite{jlabflux}.

In this study, we investigate cavities made from a sheet of niobium from Tokyo Denkai with low RRR\,=\,61 to identify the material parameters that govern flux expulsion.
We view intrinsic impurities and defects as an avenue toward understanding the mechanism of impurity-based improvements, 
coupling RF measurements on a low RRR cavity with materials characterization on samples made from the same niobium sheet to find correlations for flux expulsion improvement.
In our low RRR cavity, flux is nearly fully trapped at all thermal gradients, even after 1000\,\textdegree C annealing.
Annealing above 1000\,\textdegree C is not usually considered due to the risk of compromising the mechanical strength\,\cite{antoine}. 
No previous study has shown the possibility of full flux expulsion in low RRR material, and we ask what mechanisms in the crystal lattice limit expulsion improvement through high temperature annealing.
We find that 1200\,\textdegree C annealing enables full flux expulsion in our low RRR cavity, alongside improved RF performance.
We concentrate on changes in the material parameters that occur between 1000\,\textdegree C and 1200\,\textdegree C that correlate with this flux expulsion improvement.
While this specific sheet is unique in its composition of defects and impurities, the evolution of how we see these interact and move together during annealing can give us a predictive model for what mechanisms improve flux expulsion.
We develop a diagnostic for expulsion efficiency based on preferred crystalline orientation and dominant pinning mechanisms, and can construct a recipe for improving a cavity's flux expulsion by studying samples from that batch of material, agnostic to RRR.

\section{Cavity Testing Results}
We investigate two single-cell TESLA-shaped 1.3\,GHz cavities cut from the same sheet of low RRR niobium. According to material test results from Tokyo Denkai, the sheet from starting ingot No.~NC-1709 has RRR\,=\,61 and hardness\,=\,66\,HV. One of these, TE1AES028, is annealed at 800\,\textdegree C for RF measurements. The other one, TE1AES027, had previously been N-doped with annealing at 800\,\textdegree C, 900\,\textdegree C, and 1000\,\textdegree C for flux expulsion measurements. Because flux expulsion efficiency depends on bulk crystal structure rather than surface chemistry, the prior N-doping treatments on TE1AES027 do not affect the flux  expulsion measurements. We remove the doped surface layer via electropolishing (EP), prior to annealing at 1200\,\textdegree C for flux expulsion and RF measurements. 

We perform cavity measurements in the Vertical Test Stand at Fermilab. In preparation, the cavity is evacuated and affixed to a rack, where it is outfitted with diagnostic equipment for testing. The cavity is equipped with 6 resistive temperature detectors: 2 at the equator placed 0\textdegree~and 180\textdegree, and 2 at each iris, placed in the same orientation. We measure the thermal gradient across the cavity using the temperature sensors located at the top and bottom irises: $\Delta\text{T} = \text{T}_{\text{top}} - \text{T}_{\text{bottom}}$. 4 single-axis fluxgate magnetometers are fixed at 0\textdegree, 90\textdegree, 180\textdegree, and 270\textdegree~on the cavity equator to measure the field directly outside. Helmholtz coils are installed to control the magnetic field surrounding the cavity. For flux expulsion measurements, we apply a uniform field. For RF measurements, we compensate for any ambient field in order to create a zero-field environment. Coaxial RF cables are connected to the fundamental power coupler and pickup probe that couple the RF power into and out of the cavity\,\cite{danielThesis}. The cavity is then lowered into the dewar, and the top plate is connected to instrumentation outside the dewar via coaxial RF cables. We control the temperature by transferring liquid helium in the dewar, boiling helium via heating elements, and pumping out gaseous helium.

\subsection{Flux Expulsion}

\begin{figure}[!htb]
   \centering
   \includegraphics*[width=\columnwidth]{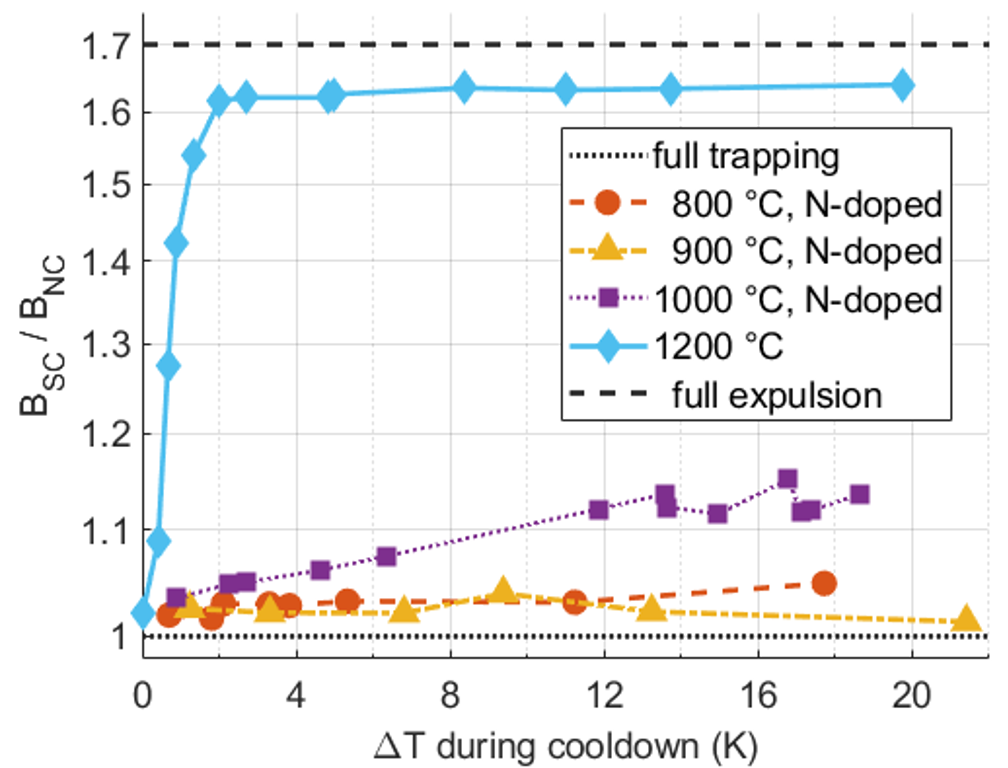}
   \caption{Flux expulsion ratio $\text{B}_\text{SC}/\text{B}_\text{NC}$ versus thermal gradient of the low RRR cavity after different heat treatments. Doped surface layer is removed via electropolishing prior to 1200\,\textdegree C treatment. Full flux expulsion is enabled after 1200\,\textdegree C annealing for $\text{$\Delta$T}>2$\,K.\label{fig:fluxexp}}
\end{figure}

We quantify flux expulsion via measurements of the magnetic field while cooling down across $\text{T}_\text{c}$ in a 20\,mG applied field\,\cite{samflux}. We take the ratio of the field above ($\text{B}_\text{NC}$) and below ($\text{B}_\text{SC}$) the superconducting transition, once the field no longer fluctuates with time. If flux is fully expelled, we observe $\text{B}_\text{SC}/\text{B}_\text{NC}\approx$\,1.7, characteristic of the TESLA-shaped geometry\,\cite{cooldynamic}. If flux is fully trapped, we observe $\text{B}_\text{SC}/\text{B}_\text{NC}\approx$\,1. We perform several cooldowns starting at different temperatures, so that we could achieve a wide range of $\Delta$T's while crossing through $\text{T}_\text{c}$. For different cooldowns, we plot $\text{B}_\text{SC}/\text{B}_\text{NC}$ versus $\Delta$T in Fig.\,\ref{fig:fluxexp} to understand the efficiency of flux expulsion.

The key result of this study is that the low RRR cavity achieves full flux expulsion with $\text{B}_\text{SC}/\text{B}_\text{NC}>$\,1.6 after 1200\,\textdegree C annealing for $\text{$\Delta$T}>2$\,K. Our flux expulsion results are largely consistent with previous studies, where the fraction of magnetic field trapped during cooldown increases with decreasing RRR of the cavity\,\cite{jlabflux}. Myneni \textit{et~al.} studied medium grain material with RRR\,$\sim$\,100\,\cite{mg}. With 800\,\textdegree C annealing, their flux expulsion was poor compared to large grain (LG) material but similar to that of fine grain (FG) material. After 1000\,\textdegree C annealing, they observed some improvement up to $\text{B}_\text{SC}/\text{B}_\text{NC}\sim$\,1.4 for $\text{$\Delta$T}>4$\,K, but worse than LG and FG cavities annealed at high temperature. This is slightly better than our low RRR cavity after 1000\,\textdegree C annealing, but still not full expulsion. Khanal \textit{et~al.} observed improvement between 800\,\textdegree C and 1000\,\textdegree C for their cold-worked cavity with RRR\,$\sim$\,212\,\cite{Khanalnew}. After 1000\,\textdegree C annealing, they achieve full expulsion for $\text{$\Delta$T}>2$\,K, similar to our low RRR cavity after 1200\,\textdegree C annealing. We observe improvement only above 1000\,\textdegree C, showing our low RRR material requires higher temperature annealing to improve flux expulsion. In particular, we focus on changes in the material characteristics that occur between 1000\,\textdegree C and 1200\,\textdegree C.

\subsection{RF Behavior}

\begin{figure}[!htb]
   \centering
   \includegraphics*[width=\columnwidth]{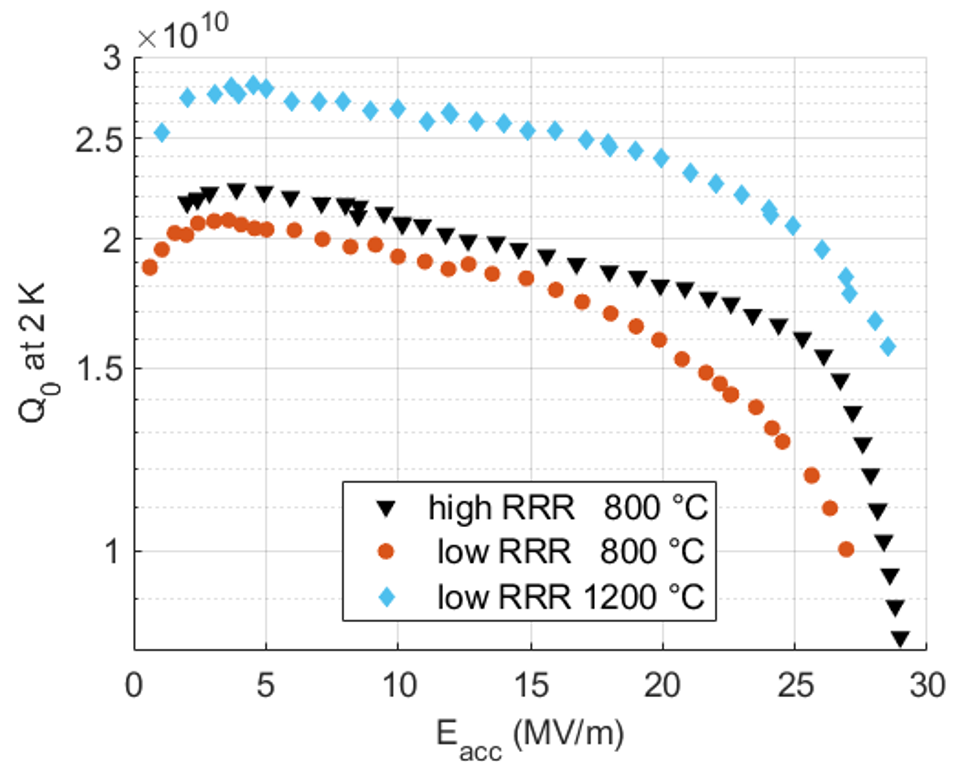}
   \caption{$\text{Q}_0$ versus $\text{E}_\text{acc}$ at 2\,K for the low RRR cavity after 800\,\textdegree C and 1200\,\textdegree C annealing, compared with a high RRR cavity after 800\,\textdegree C annealing.\label{fig:q}}
\end{figure}

We measure the $\text{Q}_0$ at a given $\text{E}_\text{acc}$ by maintaining the cavity at its resonant frequency via phase-locked loop, then inputting power and measuring the reflected and transmitted power via coaxial couplers\,\cite{hasan}. Uncertainty of 4\% is accepted as a good approximation for $\text{Q}_0$ and $\text{E}_\text{acc}$ measurements\,\cite{error}. We take measurements at 2\,K and at low temperature ($<$\,1.5\,K). In Fig.\,\ref{fig:q}, we plot $\text{Q}_0$ versus $\text{E}_\text{acc}$ measured at 2\,K for the low RRR cavities after 800\,\textdegree C and 1200\,\textdegree C annealing, compared to a typical high RRR cavity with 800\,\textdegree C treatment.

With 800\,\textdegree C annealing, the $\text{Q}_0$ of the low RRR cavity is lower than its high RRR counterpart at all $\text{E}_\text{acc}$. The maximum $\text{E}_\text{acc}$ is lower, likely due to its lower thermal conductivity enabling earlier quench\,\cite{hasan}. The low RRR cavity does not exhibit a strong high-field Q-slope, suggesting intrinsic impurities may capture the free hydrogen thought to exacerbate the Q-slope\,\cite{hydrides}. After 1200\,\textdegree C annealing, we observe an increase in $\text{Q}_0$, such that it is now higher than the 800\,\textdegree C-annealed high RRR cavity. The low RRR cavity retains the weakened Q-slope, suggesting the mechanism behind this is unrelated to the improvement in flux expulsion. We observe a slight increase in $\text{E}_\text{acc}$ going from 800\,\textdegree C to 1200\,\textdegree C, suggesting flux expulsion improvement may not require significant change in the critical field as prerequisite.

\begin{figure}[!htb]
   \centering
   \includegraphics*[width=\columnwidth]{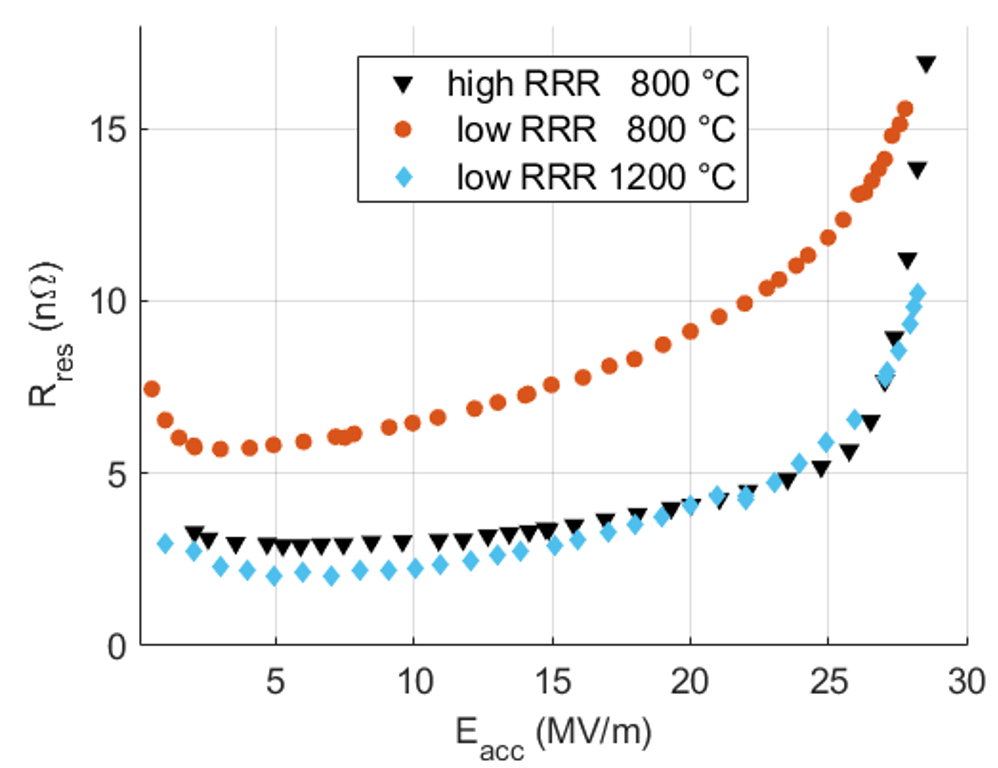}
   \caption{R$_\text{res}$ versus $\text{E}_\text{acc}$ for the low RRR cavity after 800\,\textdegree C and 1200\,\textdegree C annealing, compared with a high RRR cavity after 800\,\textdegree C annealing.\label{fig:Rr}}
\end{figure}

Surface resistance is the geometry factor divided by $\text{Q}_0$. The temperature-independent component, residual resistance (R$_\text{res}$=R$_0$+R$_\text{flux}$), comes from impurities and defects in the superconducting lattice (R$_0$), as well as flux trapped during cooldown or quench (R$_\text{flux}$). R$_\text{res}$ is measured at $<$\,1.5\,K, when the temperature-dependent component vanishes. We plot R$_\text{res}$ versus $\text{E}_\text{acc}$ in Fig.\,\ref{fig:Rr}.

With 800\,\textdegree C annealing, the R$_\text{res}$ of the low RRR cavity is consistently above that of a high RRR cavity. 1200\,\textdegree C annealing brings the low RRR cavity's R$_\text{res}$ equal to that of a high RRR cavity. High R$_\text{res}$ has historically limited the use of low RRR niobium, making its reduction alongside improved flux expulsion a promising result.

\begin{figure}[!htb]
   \centering
   \includegraphics*[width=\columnwidth]{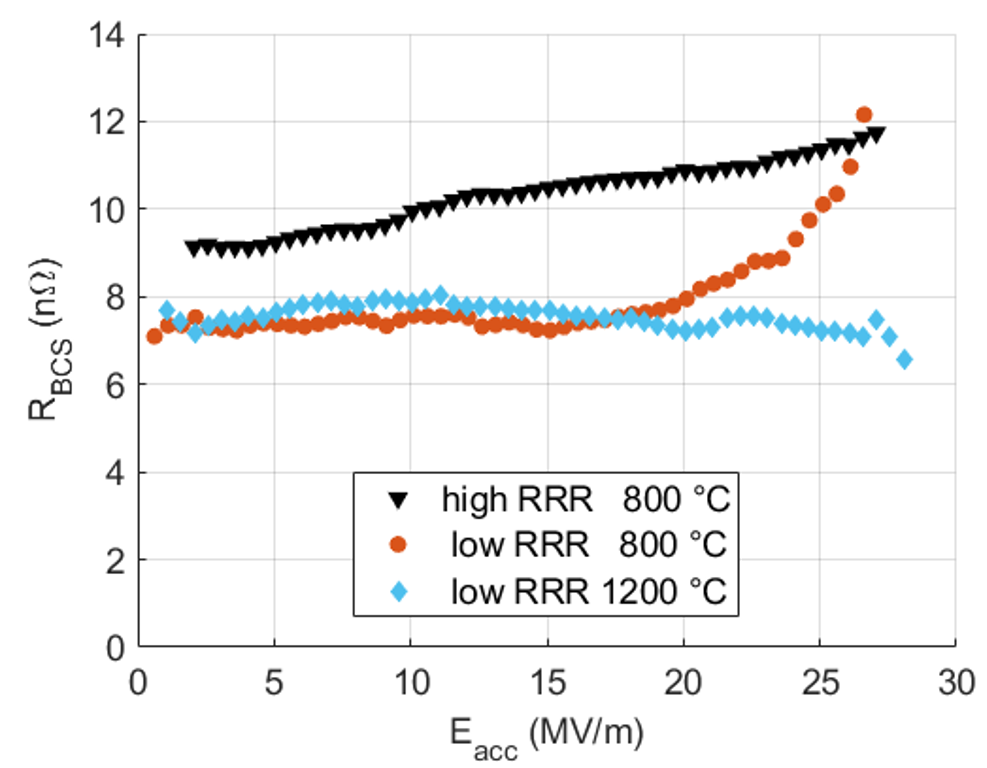}
   \caption{$\text{R}_\text{BCS}$ versus $\text{E}_\text{acc}$ at 2\,K for the low RRR cavity after 800\,\textdegree C and 1200\,\textdegree C annealing, compared with a high RRR cavity after 800\,\textdegree C annealing.\label{fig:bcs}}
\end{figure}

BCS resistance ($\text{R}_\text{BCS}$) is the difference between the total surface resistance and R$_\text{res}$. This temperature-dependent component represents the microwave dissipation by thermally excited quasiparticles associated with broken Cooper pairs\,\cite{hasannew,mattisbardeen, bcs,danielThesis}. We plot $\text{R}_\text{BCS}$ versus $\text{E}_\text{acc}$ at 2\,K in Fig.\,\ref{fig:bcs}.

With 800\,\textdegree C annealing, we observe low $\text{R}_\text{BCS}$ in the low RRR cavity, compared to that of its high RRR counterpart, at low and medium $\text{E}_\text{acc}$. We attribute this behavior to intrinsic impurities and defects decreasing the mean free path within the penetration depth. We found previously that the low RRR material has about twice as much oxygen in the bulk compared to high RRR material\,\cite{meipac24}. The impurities could dominate the low R$_\text{BCS}$ of the low RRR material, but they do not dominate the RRR itself, discussed further in Appendix~\ref{supp:sims}\,\cite{RRRcalc,schulze}. After 1200\,\textdegree C annealing, the low $\text{R}_\text{BCS}$ is extended toward high $\text{E}_\text{acc}$. As defects are removed, the low $\text{R}_\text{BCS}$ proliferates, suggesting impurities dominate the $\text{R}_\text{BCS}$. While most of the improvement takes place in the R$_\text{res}$, it is promising that we retain the low $\text{R}_\text{BCS}$ benefits of low RRR's dirty surface as we resolve the issues of its dirty bulk. 

\begin{figure}[!htb]
   \centering
   \includegraphics*[width=\columnwidth]{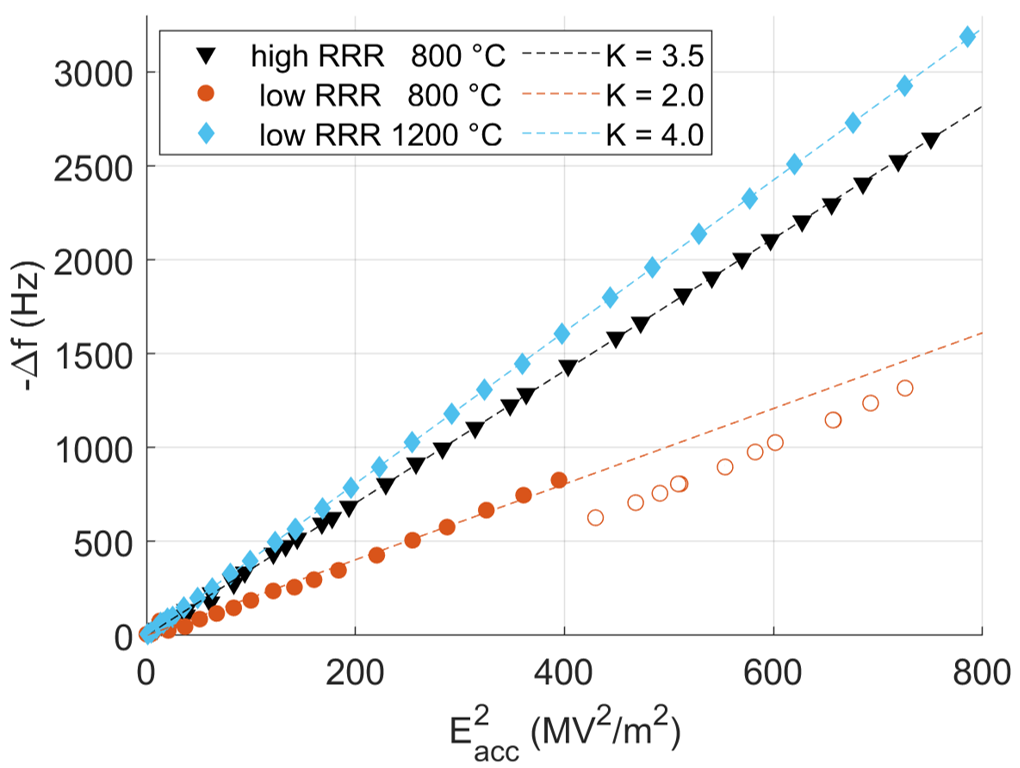}
   \caption{Lorentz force detuning $\Delta$f = f - f$_0$ versus $\text{E}_\text{acc}^2$  at 2\,K for the low RRR cavity after 800\,\textdegree C and 1200\,\textdegree C annealing, compared with a high RRR cavity after 800\,\textdegree C annealing. Open circles are post-quench.\label{fig:deltaf}}
\end{figure}

A concern about annealing at 1200\,\textdegree C is that high temperature treatments have a detrimental effect on the mechanical integrity of bulk niobium, becoming too soft and worsening the Lorentz force detuning of the cavity\,\cite{antoine}. In Fig.\,\ref{fig:deltaf}, we observe the relation between $\text{E}_\text{acc}$ and the change in resonant frequency $\Delta\text{f}=-\text{K}\,\text{E}_\text{acc}^2$, where K is a coefficient with units Hz(MV/m)$^{-2}$\,\cite{TTC}. The frequency resolution of the phase-locked loop is 0.01\,Hz, so error for this measurement is smaller than the data markers in Fig.\,\ref{fig:deltaf}\,\cite{error}.

With 800\,\textdegree C annealing, we observe less detuning in the low RRR cavity than in a high RRR cavity. Above 20\,MV/m, we note a shift in frequency for data taken after a quench. From this shift, we infer that some flux was trapped during quench. While we often consider the change in surface resistance from trapped flux, the imaginary component of the complex AC impedance is also affected. The amplitude of the vortex response to the AC field is an additional nonlinear channel of impedance, which appears in the frequency response via this lossless component\,\cite{martina2016,daniel26}. After 1200\,\textdegree C annealing, the low RRR cavity detuning doubles, now similar to the high RRR cavity with 800\,\textdegree C annealing. This similarity suggests that the 1200\,\textdegree C annealed low RRR material could be adequate for accelerator application\,\cite{TTC}.

\section{Materials Characterization Results}

We investigate how the low RRR material properties evolve upon subsequent rounds of high-temperature annealing. We anneal the samples from 800\,\textdegree C up through 1200\,\textdegree C, each for 3 hours. We use several material characterization methods to pinpoint what properties correlate with flux expulsion improvement. The results are summarized in Table~\ref{table:stats}.

\begin{table*}
    \centering
    \setlength{\tabcolsep}{8pt}
    \caption{Low RRR Sample Statistics \label{table:stats}}
    \begin{tabular}{rclccccll}
        \toprule
        sample~~~~\,   &RRR\,$^\text{a}$&grain size      &median     &median&Vickers  & $\text{T}_\text{c}$& ~\textmu$_0\text{H}_\text{c1}$& ~\textmu$_0\text{H}_\text{c2}$\\ 
        condition~~~~&   &~No.\,\cite{ASTM}&grain size &LAM   &Hardness&     &      &    \\
        \hline
        &   &~~(G)             &(\textmu m)&(deg) &(HV)    & (K) & ~(mT) & ~(mT)\\ 
        \hline
        as Received~~                 &35 &8.3$\pm$2.1&14.3&0.13&87$\pm$2&9.21$\pm$0.10&106$\pm$10&452$\pm$16\\
        800\,\textdegree C/3\,hours &63 &8.9$\pm$2.2&10.7&0.12&68$\pm$1&9.23$\pm$0.08&~\,99$\pm$7&446$\pm$13\\
        900\,\textdegree C/3\,hours &   &7.6$\pm$1.8&19.5&0.12&65$\pm$3&9.23$\pm$0.01&~\,76$\pm$8&449$\pm$6\\
        1000\,\textdegree C/3\,hours&128&7.3$\pm$1.7&22.3&0.11&60$\pm$3&9.24$\pm$0.01&~\,98$\pm$9&430$\pm$6\\
        1100\,\textdegree C/3\,hours&   &5.3$\pm$2.5&36.8&0.09&61$\pm$2&9.23$\pm$0.02&~\,93$\pm$13&450$\pm$6\\
        1200\,\textdegree C/3\,hours&   &2.2$\pm$1.5&136 &0.07&59$\pm$2&9.22$\pm$0.04&109$\pm$8&464$\pm$9\\
        \toprule
    \end{tabular}
    \\$^\text{a}$~The availability of liquid helium was limited, so we were only able to take this measurement for 3 samples.
\end{table*} 

We measure the ratio of the resistivity at room temperature to its residual value just above $\text{T}_\text{c}$ using a 4-point resistance measurement on a rod approximately 3\,mm by 3\,mm by 6\,cm. Using silver epoxy suitable for maintaining electrical contacts at cryogenic temperatures, we attach the rod to four leads, evenly spaced, along the 6\,cm length. The outer wires apply a constant current of 1\,A, and the inner wires measure the voltage response as a function of temperature. Electrical transport measurements were performed using a Keithley 2400 source meter and 2182A nanovoltmeter. The RRR was evaluated in a 14/16 Tesla cryostat equipped with a variable-temperature insert, which enabled measurement over the range 4\,K to 300\,K.   The availability of liquid helium was limited, so we were only able to take the RRR measurement for 3 of the sample conditions. We might expect the RRR to continue increasing above 1000\,\textdegree C as the other material parameters continue changing, though it would be ideal to compare the RRR after 1200\,\textdegree C with a typical high RRR material.

\subsection{Time-of-Flight Secondary Ion Mass Spectrometry}

\begin{figure}[!htb]
   \centering
   \includegraphics*[width=.97\columnwidth]{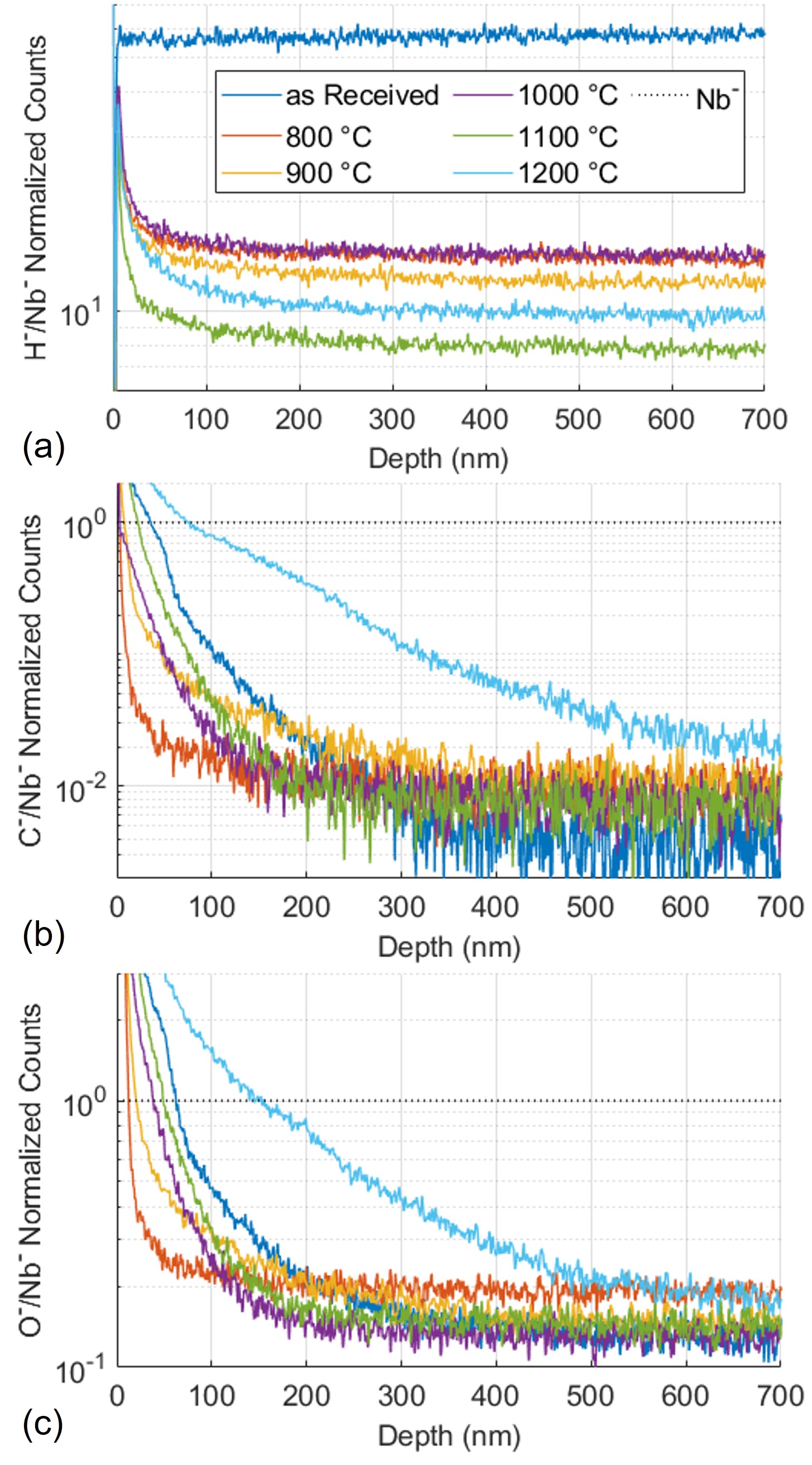}
   \caption{Normalized (to niobium signal) concentration depth profiles for (a)\,hydrogen, (b)\,carbon, and (c)\,oxygen.  The profiles compare relative concentrations between the samples to show how the impurity content changes with annealing temperature.\label{fig:sims}}
\end{figure}

We perform time-of-flight secondary ion mass spectrometry (ToF-SIMS) to characterize the impurity depth profiles of the material. RRR is a bulk measurement, so would not be sensitive to slight variations of impurity concentration on the surface. All samples in this study are in EP condition, where the surface and bulk are made uniform \cite{fumio}. As a result, we do not focus on impurities found only at the surface ($<100$\,nm). We investigate all possible impurities by searching for peaks at every mass to charge ratio. In Fig.\ref{fig:sims}, we highlight the only significant impurities, as the others are not interesting for this study. We normalize the signal from each impurity point-to-point with the Nb$^-$ signal. Depth is calibrated by defining the sputter time at which the Nb$_2$O$_5$ signal reaches the noise limit as 5\,nm, the accepted thickness of the surface pentoxide\,\cite{oxidethickness}.

In Fig.\,\ref{fig:sims}(a), we observe the highest concentration of hydrogen in the as received sample, prior to any annealing. The hydrogen concentration is significantly reduced after 800\,\textdegree C annealing, and continues to decrease slightly after higher temperature annealing, but is lowest at 1100\,\textdegree C, and increases slightly after 1200\,\textdegree C. This behavior is consistent with the degassing of hydrogen post-annealing\,\cite{Qdisease, ingot}. Kneisel \textit{et al.} observed decreasing hydrogen concentration in low RRR material after annealing, as well as higher levels for FG material than for LG\,\cite{ingot}. It is known that the heat treatments required to drive out hydrogen also remove dislocations generated by plastic deformation, but this process is extremely sensitive to the microstructure of the initial material and the parameters of the furnace treatment, which may explain the changes in hydrogen we observe above 800\,\textdegree C\,\cite{bieler}.

After 1200\,\textdegree C, we observe increased carbon and oxygen at the surface in Figs.\,\ref{fig:sims}(b) and \ref{fig:sims}(c), respectively, but they reach the same concentration in the bulk as the other samples. We believe this is from furnace contamination that becomes more pronounced at high temperature. Processes such as grain boundary diffusion might be mitigated as grain size becomes large and grain boundaries become scarce\,\cite{antoine}.

One anomaly we observe is increased chlorine at the surface on the 900\,\textdegree C-annealed sample. The association with decreased H$_{\text{c}1}$ at 900\,\textdegree C is discussed further in Appendix~\ref{supp:sims} Fig.\,\ref{fig:Cl}. All other impurity concentrations, including nitrogen and tantalum, are at the noise limit in the bulk and not changing with annealing temperature.

\subsection{Vickers Hardness}

\begin{figure}[!htb]
   \centering
   \includegraphics*[width=\columnwidth]{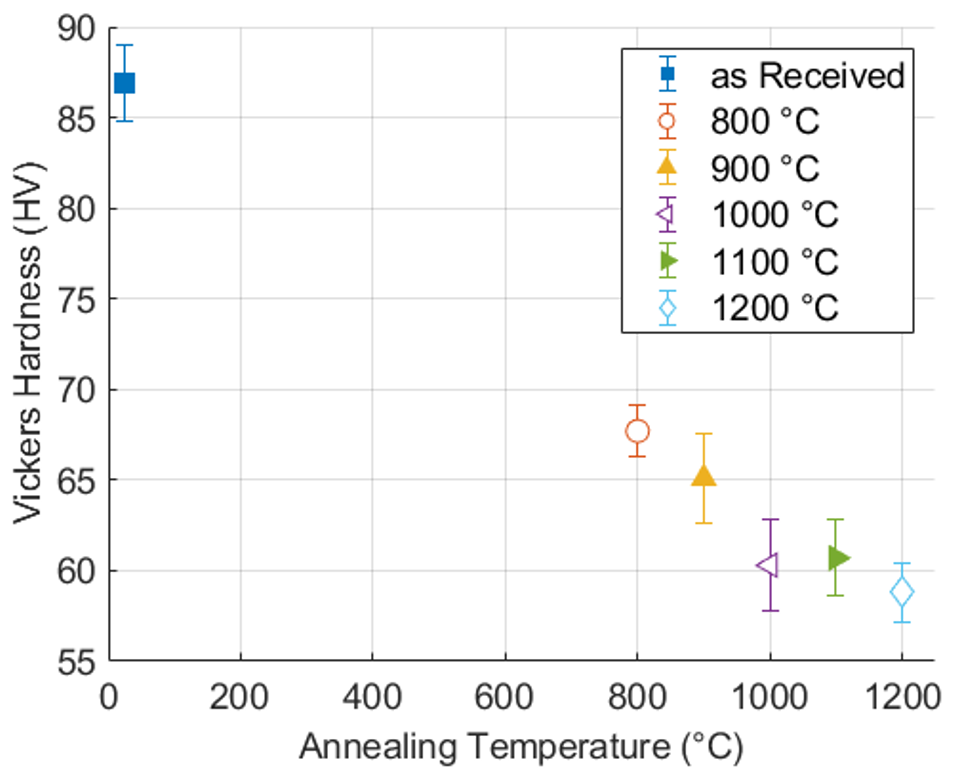}
   \caption{Vickers hardness versus annealing temperature.\label{fig:hard}}
\end{figure}

We use Vickers hardness as a surrogate for tensile strength\,\cite{recryst}. Through this quantitative measure of resistance to permanent plastic deformation, we assess changes in the mechanical properties of the material associated with annealing-induced microstructural relaxation. We perform Micro-Vickers hardness measurements using a Leco LV series hardness tester with 3 different indentation loads (50, 100, and 200\,gf), each at 2 locations, keeping other parameters constant. The resulting indentation dimensions are measured using optical imaging to calculate the hardness number in HV. We take the average over all 6 points, and plot the Vickers hardness versus annealing temperature in Fig.\,\ref{fig:hard}. 

We observe a decrease in hardness going from 87 in as received condition to 68 after 800\,\textdegree C annealing, and continuing to decrease toward 60 after 1000\,\textdegree C annealing. The hardness is approximately constant, within error, from 1000\,\textdegree C through 1200\,\textdegree C annealing. This finding is consistent with previous studies that have investigated hardness for low RRR materials\,\cite{recryst,jlab}. Prior to annealing, low RRR material tends to be harder than high RRR material\,\cite{recryst}. Ciovati \textit{et al.} observed 800\,\textdegree C annealing low RRR material can bring it within the same range as medium RRR (100-150) material prior to annealing, around HV 50-60\,\cite{jlab}. Bennet \textit{et al.} observed the hardness of 1000\,\textdegree C-annealed low RRR material was still higher than 800\,\textdegree C-annealed high RRR material\,\cite{recryst}. Khanal \textit{et al.} investigated cold-worked niobium versus traditional SRF-grade material\,\cite{Khanalnew}. Although the RRR of their cold-worked sheet was 212, its microstructure exhibited many similarities to low RRR material. Its hardness started at 100 in as received condition, sat around 80 between 300\,\textdegree C and 600\,\textdegree C, and dropped sharply toward 50--60 as it recrystallized between 600\,\textdegree C and 800\,\textdegree C, where it remained up through 1000\,\textdegree C\,\cite{Khanalnew}. The hardness of low RRR material appears to undergo a step decrease during recovery/recrystallization before stabilizing near high RRR hardness levels. 

\subsection{Electron Backscatter Diffraction}

\begin{figure}[!htb]
   \centering
   \includegraphics*[width=\columnwidth]{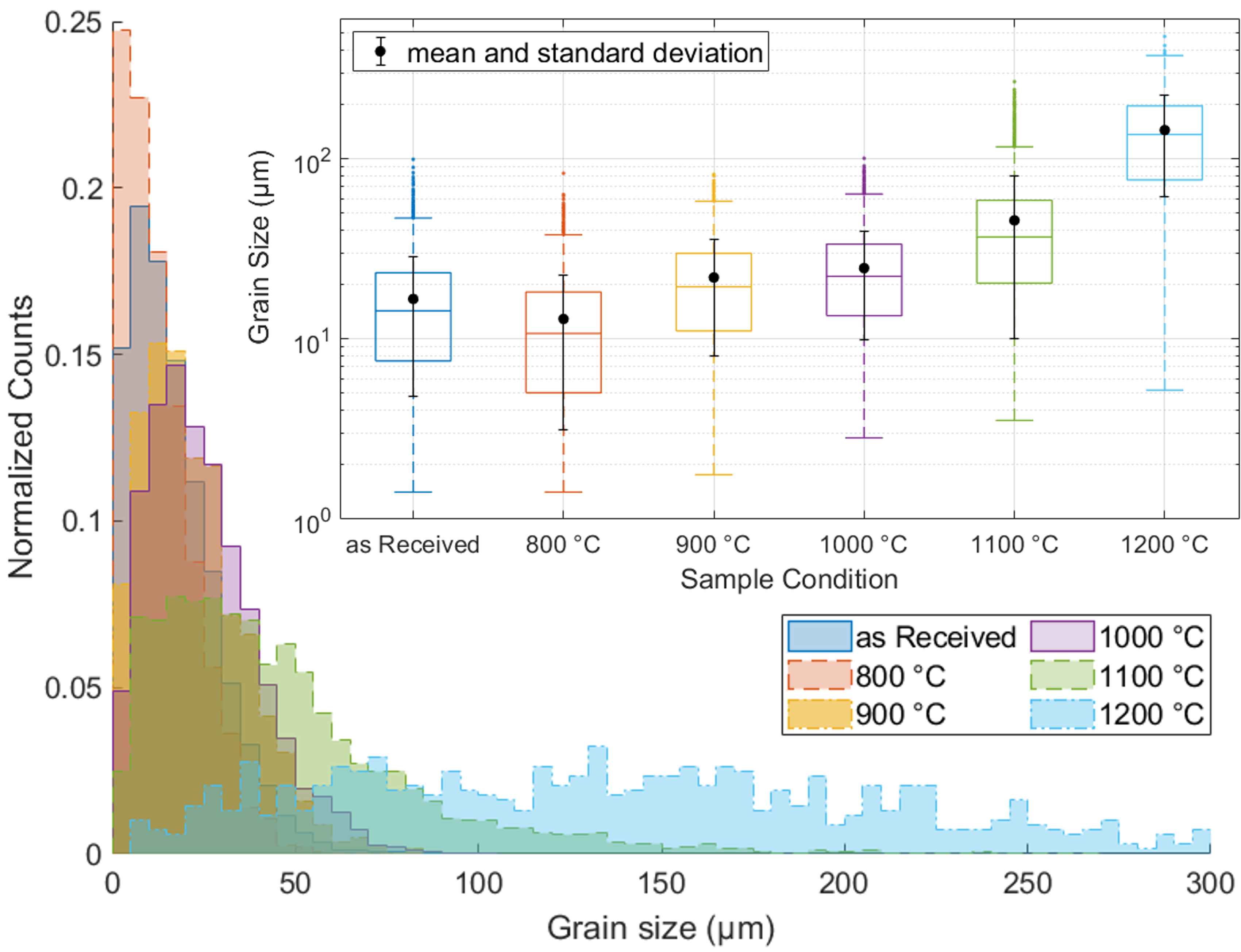}
   \caption{Histogram and box plot (inset) of grain size for different heat treatments.\label{fig:size}}
\end{figure}

We perform electron backscatter diffraction (EBSD) to observe defects at the sample surface. Images from scanning electron microscopy are processed by the AZtecCrystal software into maps of the crystal structure\,\cite{ebsd}. Because grain boundaries are known to increase scattering, it is necessary to investigate their effect on the niobium lattice\,\cite{antoine,ingot,boundarysegregation}. A grain is defined as a region of the crystal structure showing the same crystalline orientation, with its boundary having a change in orientation. 
Our threshold angle for a grain boundary is 2\textdegree, so this includes many boundaries that would be considered low-angle grain boundaries\,\cite{LAGB}. We plot grain size as the square root of the grain area in Fig.\,\ref{fig:size}.

While we observe a fourfold increase in the rod's RRR going from as received condition to after 1000\,\textdegree C annealing, rapid grain growth only occurs above 1000\,\textdegree C and is most pronounced at 1200\,\textdegree C. Since there are different methods for calculating grain size, we include the ASTM grain size number $\text{G} = 3.321928\,\text{log}_{10}(\text{N}_\text{A})\,-\,2.954$ in Table~\ref{table:stats}, where $\text{N}_\text{A}$ is the number of grains per square mm\,\cite{ASTM}. We calculate $\text{N}_\text{A}$ by dividing the total number of grains by the sum of their areas in order to provide information about a large percentage of the sample surface over many images. Uncertainty for G is calculated using the standard deviation of grain area, giving us information about the uniformity of grain size. The distribution is skewed toward larger grains, so we look at the median and inter-quartile range via box plot. 

\begin{figure*}
    \centering
    \includegraphics*[width=\textwidth]{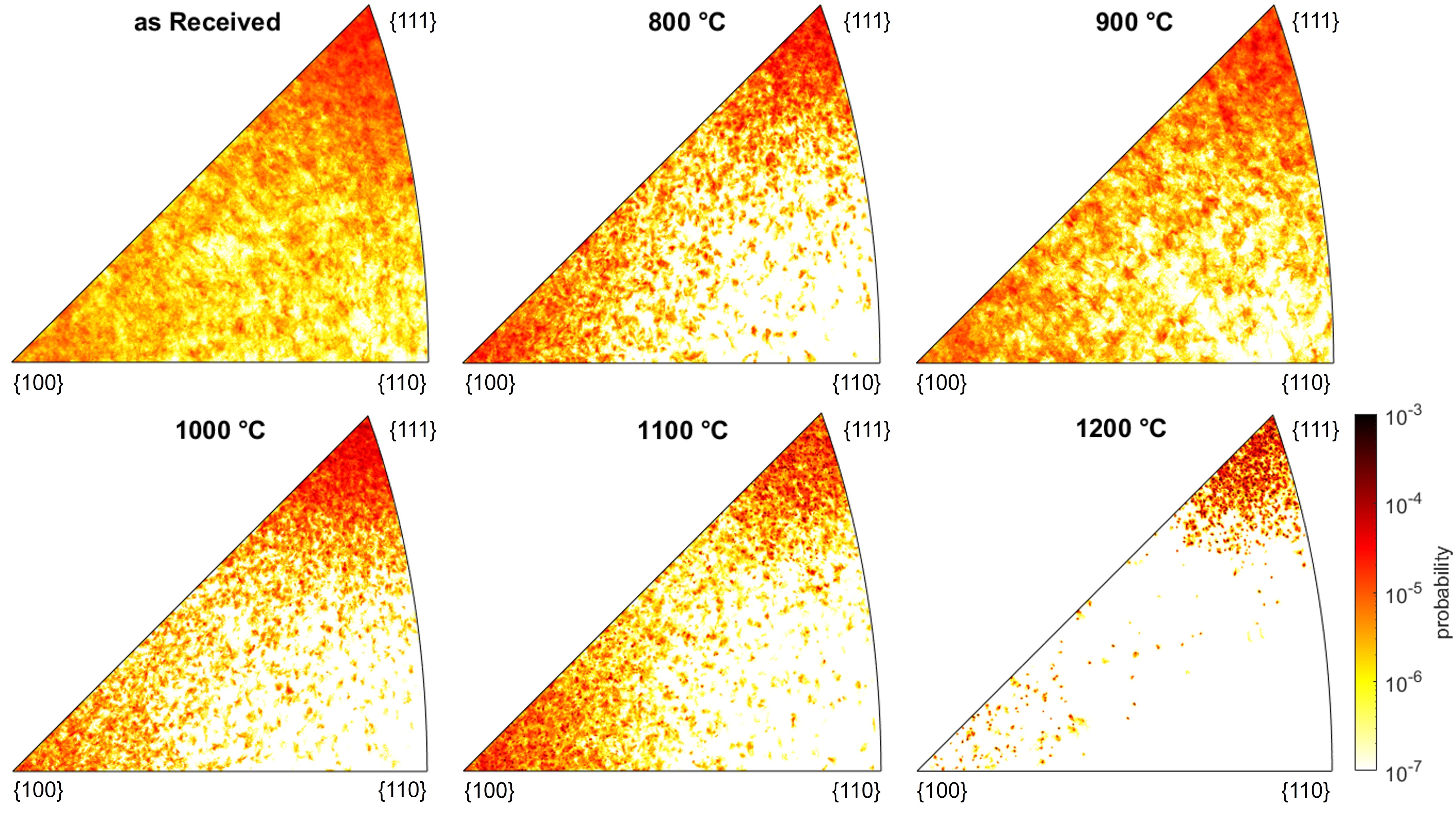}
    \caption{Inverse pole figures from normal direction (ND) show the evolution of the preferred crystalline orientation for increasing annealing temperature toward \{111\}.\label{fig:ipf}}
\end{figure*}

Each pixel of the EBSD maps has the detected euler angles at that location in the crystal lattice: e$_1=\phi_1$, e$_2=\Phi$, and e$_3=\phi_2$. The miller indices (hkl), whose order is interchangeable for representing families of planes \{hkl\}, are h\,=\,$\sin{\Phi}\sin{\phi_2}$, k\,=\,$\sin{\Phi}\cos{\phi_2}$, and l\,=\,$\cos{\Phi}$. We represent the distribution of plane orientations facing the surface normal direction (ND) via inverse pole figures in Fig.\,\ref{fig:ipf}. We aggregate each pixel over many images to better represent the entire sample's surface in a normalized 2D histogram in polar coordinates, where $\Phi$ is the distance from the origin (at \{100\}) and $\phi_2$ is the angle from the x axis. The corners of the wedge represent the families of planes \{100\},\{110\}, and \{111\}, and the area in between represents all orientations as linear combinations of those planes.

From 800\,\textdegree C up through 1100\,\textdegree C, we observe a preference toward the \{100\} and \{111\} orientations. Only at 1200\,\textdegree C does the preference shift entirely toward \{111\}.
These observations are consistent with the texture of rolled niobium, which does not achieve \{110\} orientations and shifts toward \{111\} during recrystallization\,\cite{Umezawa:ipac24,yamaguchi,bieler}. The preference of \{111\} indicates that recrystallization of the low RRR material occurs between 1100\,\textdegree C and 1200\,\textdegree C.

\begin{figure}[!htb]
   \centering
   \includegraphics*[width=\columnwidth]{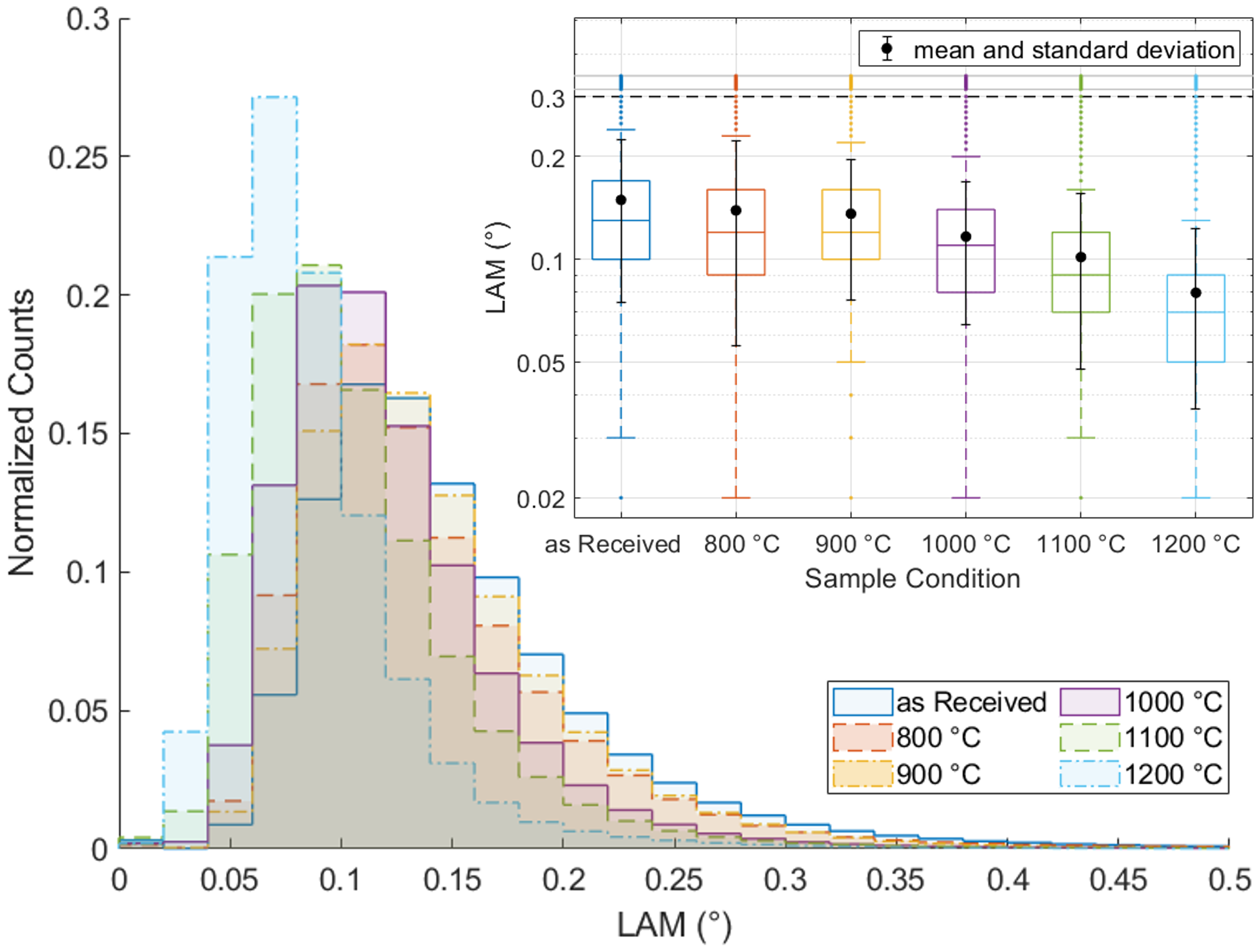}
   \caption{Histogram and box plot (inset) of local average misorientation for different heat treatments. \label{fig:LAM}}
\end{figure}

The local average misorientation (LAM) is the deviation in orientation from a grain's average orientation, and is proportional to the density of geometrically necessary dislocations that must be present for a crystal to have curvature\,\cite{bieler2015}. We plot the LAM for each pixel in Fig.\,\ref{fig:LAM}.

For increasing temperature, we observe a decrease in LAM as well as a decrease in the spread of misorientation. Our definition of a grain boundary at 2\,\textdegree~means we have many outliers above 0.5\,\textdegree~not seen on the histogram. Because of this, we see the mean LAM is consistently larger than the median in the box plot. To compare the samples in Table~\ref{table:stats}, we use the median, as it gives a better representation about the center of the distribution. 

\subsection{X-ray Diffraction}

We perform X-ray diffraction using a Rigaku Smartlab Gen2 3\,kW instrument to understand the behavior of the diffraction planes facing the surface of the samples. We study the peak position, the shape of the peak, and the width of the peak to learn about sources of strain in the material. For reference to the shape and intensity of each diffraction peak, see Appendix~\ref{supp:XRD} Fig.\,\ref{fig:xrd}.

\begin{figure}[!htb]
   \centering
   \includegraphics*[width=\columnwidth]{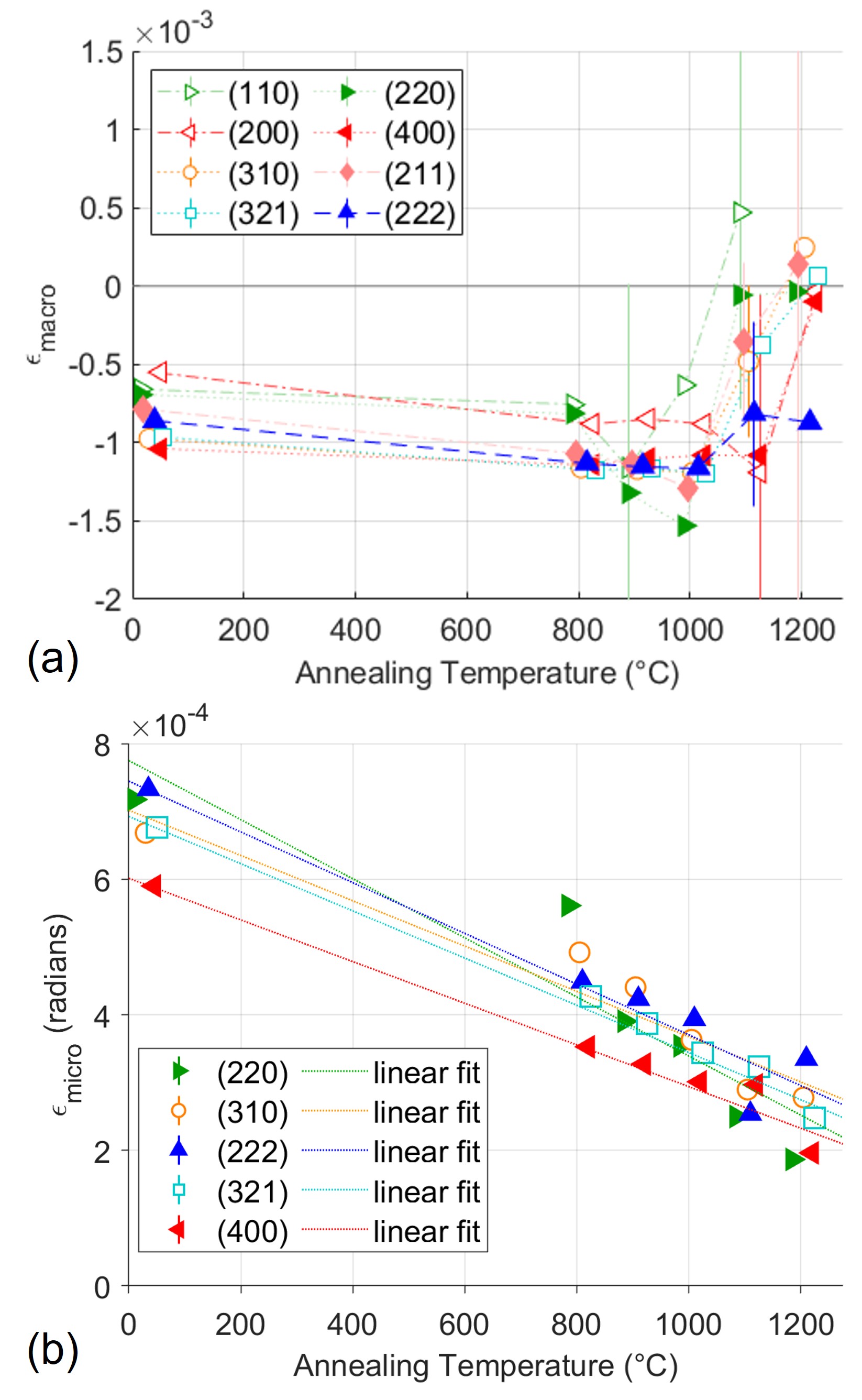}
   \caption{(a)\,$\epsilon_\text{macro}$ versus annealing temperature. Lines connecting measured data points are to guide the eye. (b)\,$\epsilon_\text{micro}$ decreases with increasing annealing temperature linearly for shown diffraction peaks. Error bars are present, but are mostly smaller than the marker size, further discussed in Appendix~\ref{supp:XRD}. Data points have been offset slightly along x axis to improve readability.\label{fig:strain}}
\end{figure}

Macrostrain ($\epsilon_\text{macro}$) describes a uniform expansion or compression of the lattice spacing. It is determined by the peak position, in comparison to the known powder diffraction peak locations in 2$\theta$, which appears as a change in the lattice constant
\begin{equation}
    \epsilon_\text{macro} = \frac{\text{a}-\text{a}_0}{\text{a}_0},\label{eqn:macro}
\end{equation}
where $\text{a}_0$\,=\,3.30332\,\AA~is the accepted lattice constant for niobium. For a plane (hkl) with a peak measured at 2$\theta$, we calculate the lattice spacing
\begin{equation}
    \text{a} = \frac{\lambda}{2\sin\theta}\sqrt{h^2+k^2+l^2},\label{eqn:a}
\end{equation}
where $\lambda$ is the wavelength of the X-ray. We use a CuK$\alpha_1$ beam with $\lambda$\,=\,1.540593\,\AA~for high resolution measurements. A positive value for $\epsilon_\text{macro}$ means the lattice spacing is expanded, and the lattice is under tensile stress. A negative value means the lattice spacing is contracted, and it is under compressive stress. We plot $\epsilon_\text{macro}$ versus annealing temperature for all measured planes in Fig.\,\ref{fig:strain}(a).

The lattice is under compressive stress fairly similarly across all orientations prior to and after 800\,\textdegree C annealing. For the (110), (211), (220), (310), and (321) planes, we observe this compression relax toward zero after 1100\,\textdegree C annealing. The \{110\} planes appear to compress further above 800\,\textdegree C prior to this relaxation. The (110) plane actually experiences tensile stress after 1100\,\textdegree C annealing and disappears entirely at 1200\,\textdegree C. The (200) and (400) planes only relax from compression with 1200\,\textdegree C annealing. Only the (222) plane remains compressed after 1200\,\textdegree C annealing.

The microstrain ($\epsilon_\text{micro}$) represents nonuniform sources of strain as well as defects in the lattice that may locally alter the lattice spacing. We are interested in this, because we suspect flux trapping takes place in dislocation tangles\,\cite{martinasrf2019}, which would appear as spread in the lattice parameter, increasing the width of the peak. $\epsilon_\text{micro}$ for a peak measured at 2$\theta$ is
\begin{equation}
    \epsilon_\text{micro} = \frac{\beta}{4\tan\theta},
\end{equation}
where $\beta$ is the peak broadening. This is the full width at half maximum of a gaussian fitted to the peak, corrected by the instrumental broadening ($\beta_i$) as $\beta^2=\text{FWHM}^2-\beta_i^2$. We plot $\epsilon_\text{micro}$ versus annealing temperature for the (220), (310), (222), (321), and (400) planes in Fig.\,\ref{fig:strain}(b).

We observe a decrease in $\epsilon_\text{micro}$ with increasing annealing temperature that is linear if we consider the as received sample to be room temperature at 25\,\textdegree C. We do not include the lower angle planes (110), (200), or (211), because there are split peaks that hinder gaussian fitting, and limited correlation between $\epsilon_\text{micro}$ and annealing temperature. These fits should be taken as a guide to the generally decreasing strain, not to define an empirical law. 

\subsection{Magnetometry}
Superconducting properties are measured using the vibrating sample magnetometer mode of the Quantum Design physical property measurement system system. These measurements are conducted on the same low RRR material machined into cylinders 7\,mm in length and 2.5\,mm in diameter, and given the same furnace treatments as the other samples. In DC magnetometry, it can be difficult to get a uniform field at the surface along the cylinder's axis because of demagnetization effects and surface pinning\,\cite{Khanalnew,antoine}. For this analysis, we ignore flux jumps caused by the damaged layer on the surface, as pinning is dominated by the bulk material properties\,\cite{antoine,jlabflux}. 

To determine the critical fields $\text{H}_{\text{c}1}$ and $\text{H}_{\text{c}2}$, we perform isothermal magnetic hysteresis loops. This involves keeping the sample at constant temperature, sweeping the applied DC magnetic field, and measuring the induced magnetic moment. We can extract $\text{H}_{\text{c}1}(\text{T})$ and $\text{H}_{\text{c}2}(\text{T})$ from these magnetization curves. We follow the method from Roy \textit{et al.} to determine the field for first flux penetration to get $\text{H}_{\text{c}1}(\text{T})$\,\cite{Roy}. To calculate $\text{H}_{\text{c}1,\text{T}=0}$, we fit the $\text{H}_{\text{c}1}(\text{T})$ data to
\begin{equation}
    \text{H}_{\text{c}1}(\text{T}) = \text{H}_{\text{c}1,\text{T}=0}[1-(\text{T}/\text{T}_\text{c})^n].
\end{equation}

Typically, the variable $n$ is fixed to 2 in this empirical equation, as it describes how fast the flux penetrates at H$_{\text{c}1}$, but experimentally the temperature dependence is slightly stronger than quadratic in (T/T$_c$) for ultra-high purity niobium (RRR\,$>$\,800)\,\cite{french}. Forcing $n$\,=\,2 meant the fits for the as received condition, 1100\,\textdegree\,C, and 1200\,\textdegree\,C were poor. Inspired by fitting methods for $\text{H}_{\text{c}2}$ in Maniscalco \textit{et al.}\,\cite{jamessrf2015}, we allow $n$ to vary for best fit of $\text{H}_{\text{c}1,\text{T}=0}$. Varying $n$ keeps the endpoints at T\,=\,0 and T$_{\text{c}}$ more stable while allowing freedom in the shape of the fit curve between those points, where the measured data is located. We observe decreasing $n$ for increasing annealing temperature, with $n$\,=\,2.8 for the as received sample and $n$\,=\,1.3 after 1200\,\textdegree\,C annealing. A larger $n$ means the decrease in $\text{H}_{\text{c}1}$ is sharper near T$_{\text{c}}$, whereas a smaller $n$ indicates a smoother descent with a lower $\text{H}_{\text{c}1}$ between the endpoints. With increasing annealing temperature, this could suggest an earlier entry into the vortex state at measured temperatures, even though we do not observe a correlation between the zero temperature $\text{H}_{\text{c}1}$ and annealing temperature. We note that $\text{H}_{\text{c}1}$ after 900\,\textdegree\,C annealing is lower than the other samples. There is increased chlorine at the surface found only on this sample, discussed in Appendix~\ref{supp:sims} Fig.\,\ref{fig:Cl}, but this may not explain the decreased $\text{H}_{\text{c}1}$, as surface treatments and annealing temperature are known to have little effect on first flux penetration\,\cite{ingot}.

To determine $\text{H}_{\text{c}2}(\text{T})$, we separate the magnetization hysteresis loop into its ascending ($\text{M}_+$) and descending ($\text{M}_-$) branches. The irreversible magnetization $\text{M}_{\text{irr}} = \frac{1}{2}(\text{M}_+ - \text{M}_-)$ has a sharp onset at $\text{H}_{\text{c}2}$\,\cite{casalbuoni}. To calculate $\text{H}_{\text{c}2,\text{T}=0}$, we fit the $\text{H}_{\text{c}2}(\text{T})$ data to
\begin{equation}
    \text{H}_{\text{c}2}(\text{T}) = \text{H}_{\text{c}2,\text{T}=0}\frac{1-(\text{T}/\text{T}_\text{c})^2}{1+a(\text{T}/\text{T}_\text{c})^2}. \label{eqn:Hc2}
\end{equation}
The variable $a$ is typically taken as 1 or 0.4\,\cite{Hc2}, but we allow it to vary between those values to provide a best fit for $\text{H}_{\text{c}2,\text{T}=0}$. We observe $a$'s between 0.49 and 0.72, but it does not correlate with annealing temperature. We also do not observe a correlation between $\text{H}_{\text{c}2}$ and annealing temperature.

To calculate the $\text{T}_\text{c}$, we apply small constant external magnetic fields between 2 and 10 mT, and perform a temperature sweep across the superconducting transition. We then observe the change in magnetic moment from some initial value below $\text{T}_\text{c}$ to approximately 0 above $\text{T}_\text{c}$ with the characteristic "cliff" behavior \,\cite{jamessrf2015}. Various conventions have been used previously to determine $\text{T}_\text{c}$, such as the 50\% point in Maniscalco \textit{et al.}\,\cite{jamessrf2015}, and the onset where the moment first becomes nonzero in Chetri \textit{et al.}\,\cite{Tconset}. To establish a consistent convention for this work, we extract the temperature when the moment is 1\%, 10\%, 50\%, 90\%, and 99\% of the way between the initial value and 0, in addition to the onset point. We perform fits for $\text{T}_\text{c}$ for each convention as
\begin{equation}
    \text{H}_{\text{c}}(\text{T}) = \text{H}_{\text{c},\text{T}=0}[1-(\text{T}/\text{T}_\text{c})^\text{2}],
\end{equation}
where $\text{H}_{\text{c}}(\text{T})$ is the applied field, T is the extracted temperature from a given convention, and $\text{H}_{\text{c},\text{T}=0}$ is allowed to vary freely. Combining these fitted $\text{T}_\text{c}$'s with the $\text{H}_{\text{c}2}(\text{T})$'s from the hysteresis measurements, the 90\% $\text{T}_\text{c}$ convention provides the best fits for Equation\,\ref{eqn:Hc2}, so we define the zero field $\text{T}_\text{c}$ using the 90\% point. See Appendix~\ref{supp:PPMS} Fig.\,\ref{fig:critical} for plotting and fitting of the critical fields and critical temperature for all samples.

\begin{figure}[!htb]
   \centering
   \includegraphics*[width=\columnwidth]{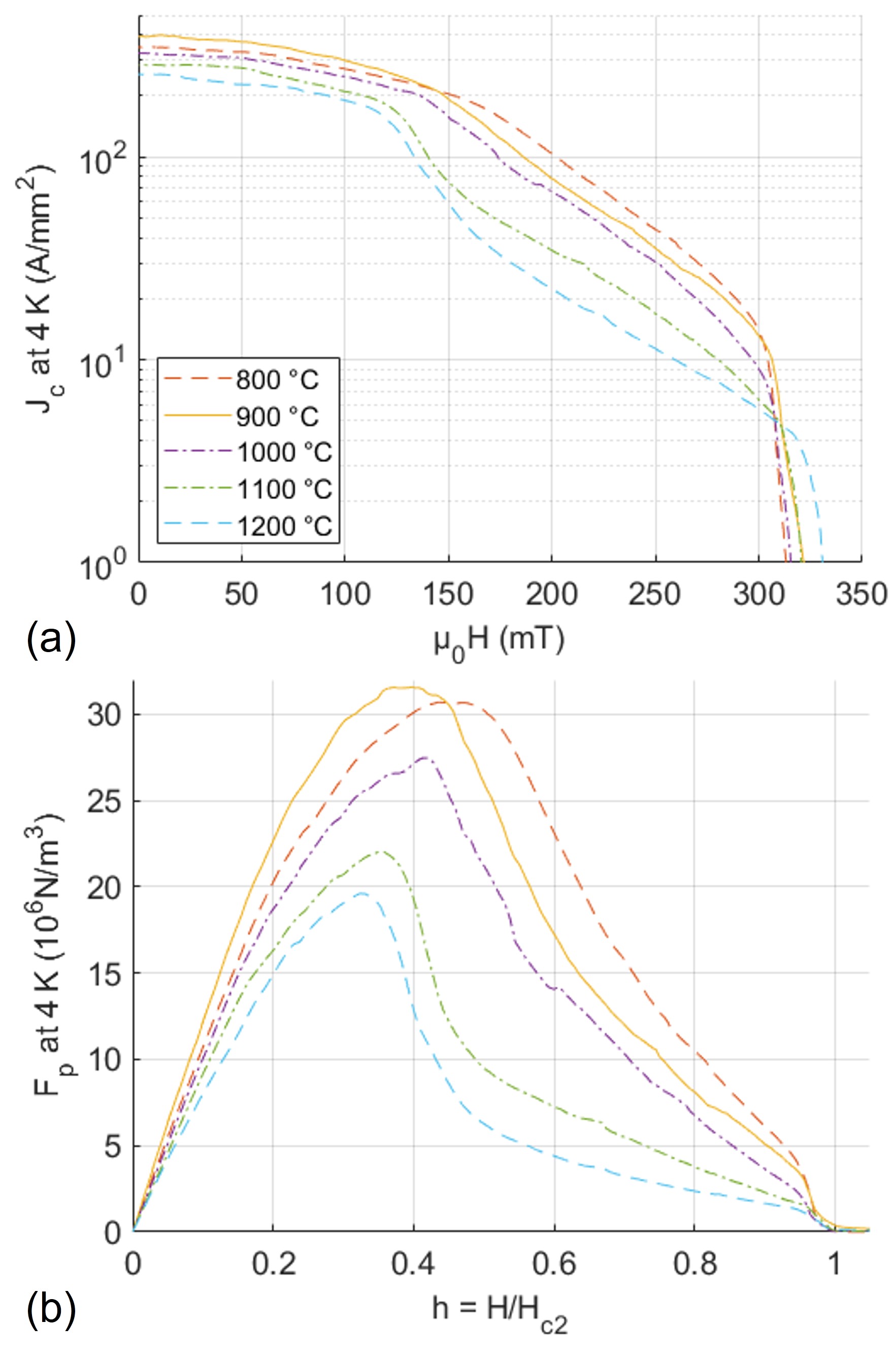}
   \caption{(a)\,Critical current density $\text{J}_\text{c}$ versus applied magnetic field measured at 4\,K for different annealing temperatures. $\text{H}_{\text{c}2}$(T\,=\,4\,K) is defined as when $\text{J}_\text{c}$ goes toward 0. Data for as received sample is in Appendix~\ref{supp:PPMS} Fig.\,\ref{fig:Jc}. (b)\,Pinning force density $\text{F}_\text{p}$ versus reduced field (h\,=\,H/$\text{H}_{\text{c}2}$) measured at 4\,K for different annealing temperatures. Data for as received sample is in Appendix~\ref{supp:PPMS} Fig.\,\ref{fig:pinning}. \label{fig:4K}}
\end{figure}

From the irreversible magnetization, we calculate the critical current density $\text{J}_\text{c}\,=\,3\text{M}_{\text{irr}}/\text{r}$, where r is the radius of the cylinder\,\cite{casalbuoni}. We plot $\text{J}_\text{c}$ versus applied field measured at 4\,K in Fig.\,\ref{fig:4K}(a). We observe that $\text{J}_\text{c}$ at zero field generally decreases with increasing annealing temperature. However, the drop from as received condition to 800\,\textdegree C is so large that it requires a different scale, shown in Appendix~\ref{supp:PPMS} Fig.\,\ref{fig:Jc}. We note $\text{H}_{\text{c}2}$ is slightly increased after 1200\,\textdegree C. We also observe a change in the shape of the curve above 1000\,\textdegree C, with an initial drop above $\text{H}_{\text{c}1}$ and a second drop at $\text{H}_{\text{c}2}$. 

From $\text{J}_\text{c}$, we find the pinning force density $\text{F}_\text{p}(\text{H})\,=\,\text{J}_\text{c}(\text{H}) \times \text{H}$\,\cite{pinningforce}. The area inside the magnetization hysteresis loop is proportional to the $\text{F}_\text{p}$, indicating pinning as a source of irreversibility\,\cite{antoine}. We are interested in the maximum of the pinning force ($\text{F}_\text{p,max}$) and at what field this maximum takes place with respect to $\text{H}_{\text{c}2}(\text{T})$. We plot $\text{F}_\text{p}$ versus the reduced field h\,=\,H/$\text{H}_{\text{c}2}$ measured at 4\,K in Fig.\,\ref{fig:4K}(b). In general, $\text{F}_\text{p,max}$ decreases with increasing annealing temperature. Similar to $\text{J}_\text{c}$, the $\text{F}_\text{p,max}$ decreases significantly between the as received condition and 800\,\textdegree C, shown in Appendix~\ref{supp:PPMS} Fig.\,\ref{fig:pinning}. We observe a similar change in shape above 1000\,\textdegree C as we did for $\text{J}_\text{c}$. The shape of the $\text{F}_\text{p}$ curve and location of $\text{F}_\text{p,max}$ tell us about the types of pinning centers and dominant mechanisms of flux pinning\,\cite{pinningforce}.

Flux lines interact with pinning centers because their superconducting properties are different than those of the bulk\,\cite{pinningforce}. This difference may present as variations in the Ginsberg-Landau $\kappa$ from non-uniform distributions of dislocations\,\cite{pinningforce,Khanalnew}. An $\text{F}_\text{p,max}$ located at high reduced field h\,$\geq$\,0.5 corresponds to these $\Delta \kappa$ pinning centers\,\cite{Khanalnew}. Alternatively, "normal" pinning centers are non-superconducting particles which can be induced to become weakly superconducting via the proximity effect\,\cite{pinningforce}. Pinning is most effective when the extent of crystalline disorder is the same order of magnitude as the coherence length\,\cite{antoine,Khanalnew}. 

Pinning centers are classified by the number of their dimensions which are larger than the spacing of flux lines\,\cite{pinningforce}. Point pins, such as vacancies and interstitial or substitutional atoms, are smaller in all directions, and can interact with only one flux line at a time, requiring an even distribution at high density for strong pinning\,\cite{pinningforce,antoine}. Linear pinning centers, such as dislocations and needle-shaped precipitates, have one dimension that is long compared to the flux line spacing\,\cite{pinningforce,antoine}. The width of a dislocation is small, as the distortions in the lattice extend only a few atoms beyond the defect\,\cite{antoine}. However, when dislocations form arrays or become entangled, they behave more like surface pinning centers\,\cite{antoine}. Dislocation cells form when the dislocations pile up into "walls" of high stress surrounding a lower stress region, often becoming a grain or subgrain boundary during recrystallization\,\cite{antoine}. Their spatial extent is around twice the coherence length, much further than the few atomic layers of distortion around most grain boundaries, another surface pinning center\,\cite{pinningforce, antoine}. Dangwal Pandey \textit{et al.} observed an excess of carbide segregation along low-angle grain boundaries at quench regions\,\cite{boundarysegregation}. These carbides are larger than the penetration depth and resist the superconducting current, causing decoupling of the grains and resulting in higher losses\,\cite{boundarysegregation}. A peak at low reduced field h\,$<$\,0.4 is representative of segregation of normal conducting precipitates near grain boundaries as point or surface pinning centers\,\cite{Khanalnew,pinningforce}. Volume pins, which are larger than the flux line spacing in all dimensions, can consist of large precipitates or thick-walled dislocation cells\,\cite{pinningforce}. Volume $\Delta \kappa$ pinning is often seen in cold-worked material, and is exacerbated by the presence of intersititials, which affect the annealed structure\,\cite{pinningforce,antoine}.

We observe the location of $\text{F}_\text{p,max}$ shift toward lower reduced field with increasing annealing temperature. Khanal \textit{et al.} had not observed significant change in the peak location with annealing their cold-worked material\,\cite{Khanalnew}. Their $\text{F}_\text{p}$ curves did not fit with any single pinning model, which inspired us to fit our 4\,K curves from Fig.\,\ref{fig:4K} to a linear combination of all pinning models to observe the dominant mechanisms. We use the Dew-Hughes pinning function models, reproduced in Table~\ref{table:pins}\,\cite{pinningforce}.

\begin{table}[h]
    \centering
    \setlength{\tabcolsep}{8pt}
    \caption{Pinning Mechanisms, adapted from\,\cite{pinningforce} \label{table:pins}}
    \begin{tabular}{ccrl}
        \toprule
        dimension &type of&pinning function&position of\\
        of pin&center&dependence on h& maximum\\
        \hline
        surface&normal&h$^{1/2}$(1-h)$^2$~~~~~&~~h\,=\,0.2\\
        point&normal&h(1-h)$^2$~~~~~&~~h\,=\,0.33\\        
        volume&$\Delta\kappa$&h(1-h)\,~~~~~~&~~h\,=\,0.5\\
        surface&$\Delta\kappa$&h$^{3/2}$(1-h)\,~~~~~~&~~h\,=\,0.6\\
        point&$\Delta\kappa$&h$^2$(1-h)\,~~~~~~&~~h\,=\,0.67\\

        \toprule
    \end{tabular}
\end{table} 

With increasing temperature, we observe a shift away from $\Delta \kappa$ pinning centers, which are dominant prior to and after 800\,\textdegree C annealing, leaving behind the normal pinning centers. After 900\,\textdegree C annealing, the point normal pinning centers become stronger than the surface $\Delta \kappa$ pinning centers. After 1100\,\textdegree C annealing, we see no further $\Delta \kappa$ pinning contribution. This reflects the reduction in concentration of dislocations and grain boundaries that act as pinning centers as the grains grow, while the impurity content remains stable. A slight increase in oxygen and carbon at the surface after 1200\,\textdegree C annealing is perhaps reflected by the contribution of surface normal pinning centers approaching that of the point normal pinning centers, as the impurities segregate along grain boundaries\,\cite{boundarysegregation}. Variations in the $\text{F}_\text{p}$ curves indicate changes in the dominant pinning mechanisms with different annealing temperatures.

Any defect with depleted superconductivity is liable to promote early vortex entry as well as pinning behavior\,\cite{antoine}. Our focus on flux trapping behavior is well represented by DC magnetometry.
For further insight about the behavior of the $\text{F}_\text{p}$ curves, the $\text{J}_\text{c}$ and $\text{F}_\text{p}$ versus external magnetic field for each sample at each measurement temperature is plotted in Appendix~\ref{supp:PPMS} Fig.\,\ref{fig:Jc} and Fig.\,\ref{fig:pinning}, respectively. Temperature dependence of the reduced field at $\text{F}_\text{p,max}$ is also discussed in Appendix~\ref{supp:PPMS} Fig.\,\ref{fig:hvsT}. 

\section{Discussion}

Annealing allows for recovery in the lattice, which is the removal of statistically-stored dislocations, but leaves behind flux-trapping defects in the superconducting lattice\,\cite{bieler,Taleff:srf25}. Partial recovery events occur at a lower temperature than recrystallization, as we observe a decrease in the LAM and $\epsilon_{\text{micro}}$ at a lower temperature than we observe for grain growth and the shift in orientation. The removal of geometrically necessary dislocations is indicative of recrystallization, as we observe the decrease in LAM is stronger above 1000\,\textdegree C. We note a larger change in the LAM when the $\epsilon_{\text{macro}}$ and $\epsilon_{\text{micro}}$ are changing together. The observed decrease in misorientation corresponds with improved RF performance\,\cite{antoine,ingot}. Primary recrystallization involves the removal of dislocations, low-angle grain boundaries, and subgrain boundaries by sweeping a high-angle grain boundary through the deformed crystal\,\cite{bieler}. During annealing, the movement of grain boundaries encourages atoms from subgrains to jump into perfect lattice sites, eliminating subgrains and most dislocations\,\cite{bieler}. Dislocations move along and within slip planes, which are preferred crystallographic directions for dislocation movement, and influence atomic diffusion during recrystallization\,\cite{antoine}. Impurities segregate preferentially to grain boundaries and dislocation substructures, stabilizing them, so that a higher annealing temperature is required to facilitate their motion\,\cite{bieler}. Bieler \textit{et al.} noted low RRR material has a higher recrystallization temperature than high RRR material, because of the higher concentration of impurities\,\cite{bieler}. After primary recrystallization, the driving force for continued grain growth is to reduce the interfacial energy of grain boundaries, as we observe the explosion in grain size after 1200\,\textdegree C annealing. The low RRR material in this study required higher annealing temperature to achieve full recrystallization and flux expulsion, in agreement with previous work\,\cite{mg,recryst,Taleff:srf25}.

The decrease in hardness is an indicator that recrystallization is taking place, but hardness alone does not provide a clear signal of the degree of recrystallization\,\cite{recryst}. Hardness is not a descriptive factor for flux expulsion improvement, as it does not change significantly from 1000\,\textdegree C to 1200\,\textdegree C, despite our observed changes in expulsion behavior. Khanal \textit{et al.} also observed a lack of correlation between hardness and flux expulsion efficiency, with their cold-worked cavity expelling better than their traditional cavity with the same hardness and same annealing temperature\,\cite{Khanalnew}. After additional 1000\,\textdegree C annealing, their cold-worked cavity reaches full expulsion with $\Delta\text{T} > 2$ K, while the hardness does not change significantly. As a result, hardness should only be used as a diagnostic for excessive softening of a material if one is concerned about the annealing temperature needed to achieve flux expulsion improvement. When minimizing detuning is critical, it is important to identify the minimum annealing temperature required for sufficient flux expulsion\,\cite{jamesflux}. Our measured hardness of 59 after 1200\,\textdegree C annealing shows that our low RRR material is resilient to high-temperature annealing. The observed critical temperatures and fields do not correlate with annealing temperature, so these may not be descriptive factors for flux expulsion improvement. Insignificant changes in DC critical fields in the sample study corroborates with the insignificant changes in maximum $\text{E}_\text{acc}$ during RF cavity testing, because the changes we observe from annealing are not focused on the surface\,\cite{wave,gurevich2017}. However, we do observe changes in the pinning mechanisms between these critical points alongside the flux expulsion improvement.

Through ToF-SIMS, we find no impurities which explain the dramatically lower RRR, so we determine crystal structure governs the RRR in this sheet\,\cite{meipac24}. This is in contrast to Dhakal \textit{et al.}, where they found similar grain structure but different interstitial impurity concentration in cavities with different RRR's\,\cite{jlabflux}. The main change in impurity content we observe is the decrease in hydrogen from before annealing to after annealing. Degassed cavities are known to be less sensitive to hydrogen uptake during subsequent chemical polishing\,\cite{antoine}. Antoine connects this phenomenon with the recrystallization and recovery of the lattice during annealing, as the quantity of crystalline defects, particularly dislocations, is reduced, leaving less preferential sites for segregation of precipitates\,\cite{antoine}. We consider hydrides as possible pinning centers\,\cite{daniel26}. The decrease in hydrogen we observe is similar to the decrease in $\text{F}_\text{p,max}$, which corroborates this connection. Large quantities of interstitial atoms are known to elastically compress the crystal lattice\,\cite{antoine}. Prior to annealing, the dominant pinning mechanism is volume $\Delta \kappa$, which could result from large congregations of hydrogen interstitials along dislocations\,\cite{pinningforce,antoine}. Local changes in the lattice spacing contribute toward $\epsilon_{\text{micro}}$, which undergoes a similar decrease as the hydrogen concentration, suggesting these changes could be related to a recovery event.

We identify grain size as a feature that changes drastically between 1000\,\textdegree C and 1200\,\textdegree C, alongside the improvement in flux expulsion. Khanal \textit{et al.} reported that specification for FG ($<50$ µm) material leads to receiving sheets with incomplete recrystallization, where dislocation structures obstruct grain growth during annealing\,\cite{Khanalnew}. This resulted in a bimodal microstructure in which FG regions exhibit poor flux expulsion. Their cold-worked cavity, on the other hand, developed a more uniform microstructure after annealing. They observed that flux expulsion directly correlates to the non-uniformity of grain size rather than the average grain size. Their observation that the initial sheet condition is more predictive of the cavity microstructure than the deformation of the sheet into a cavity shows how the results from sample studies are translatable to cavities.

Below 1200\,\textdegree C, we observe preference in grain orientation toward \{100\} and \{111\}. The preference consolidates toward \{111\} at 1200\,\textdegree C, alongside improved flux expulsion. Other studies have correlated recrystallization and improved RF performance with this shift\,\cite{boundarysegregation,bieler}. The observed shift in preference toward \{111\} indicates that recrystallization of the low RRR material occurs between 1100\,\textdegree C and 1200\,\textdegree C. The annealing temperature for this orientation shift coincides with the improvement in flux expulsion, suggesting these mechanisms could be related. Notably, there is no observed (110) X-ray diffraction peak after 1200\,\textdegree C, which corroborates our EBSD findings. Bieler \textit{et al.} described \{100\} and \{111\} as the stable orientations, with \{111\} being specifically desirable for uniform large strain formability, being considered "hard"\,\cite{bieler}. The stability of \{100\} and \{111\} planes may explain their resistance to relaxation during high-temperature annealing. In cavity studies, Dangwal~Pandey \textit{et al.} observed quench regions having smaller grains with more \{100\} orientations, whereas cold regions had larger grains with more \{111\} orientations\,\cite{boundarysegregation}. Hotspots are attributed to the presence of vortices, which can come from initially trapped flux during cooldown or from early flux penetration with increasing RF field\,\cite{antoine}. 
Martinello observed defects such as smaller grains, higher density of low-angle grain boundaries, larger density of dislocations, and higher LAM located at hotspots, which aligns with our findings for poorly expelling low RRR material\,\cite{martinasrf2019}. We suggest grain size and grain orientation are correlated, and \{111\} grains might tend to grow more than other grains during annealing. 

\begin{figure}[!htb]
   \centering
   \includegraphics*[width=\columnwidth]{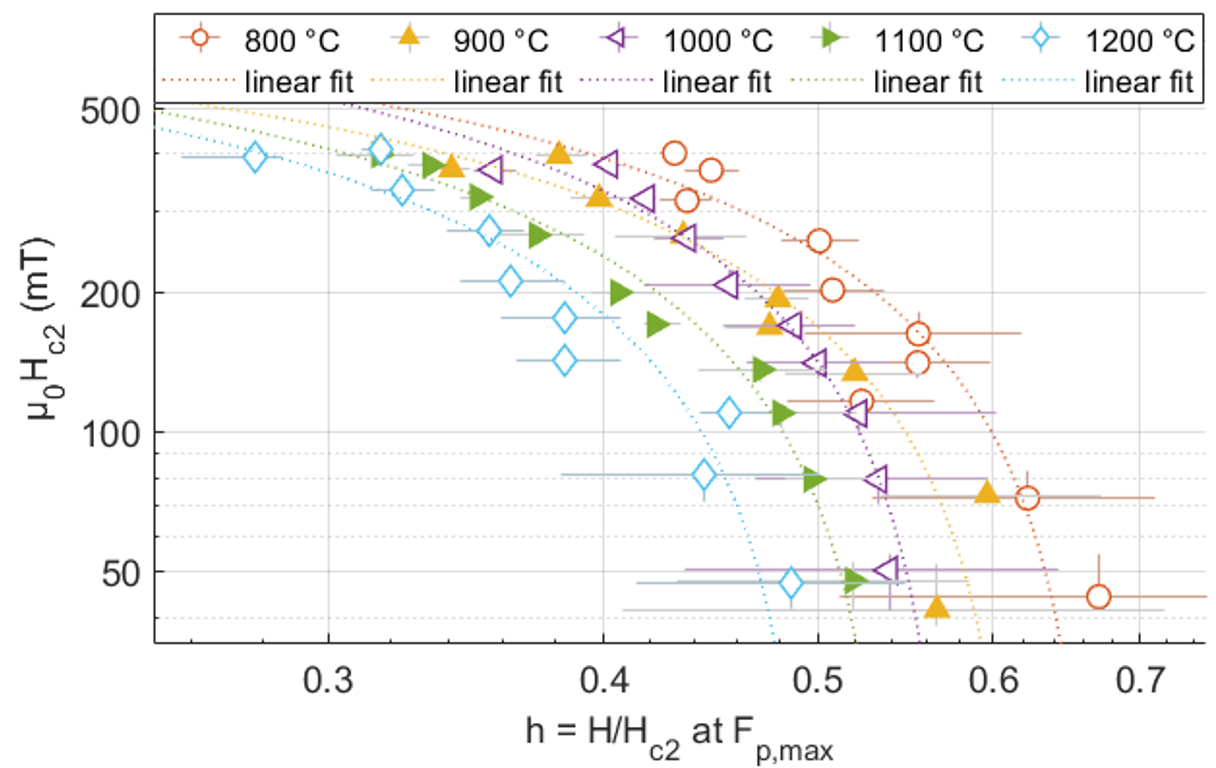}
   \caption{$\text{H}_{\text{c}2}$ versus reduced field at $\text{F}_\text{p,max}$. Linear fit curves show zones of correlated decrease in $\text{H}_{\text{c}2}$ with decrease in the $\text{F}_\text{p,max}$ location. Data for the as received sample is shown in Appendix~\ref{supp:PPMS} Fig.\,\ref{fig:hEP}. Our method for calculating error bars is discussed in Appendix~\ref{supp:PPMS}.\label{fig:Hc2Fp}}
\end{figure}

Irreversibility, and proportionally, J$_{\text{c}}$, are related to the crystalline state of the material, and recrystallization can increase the reversibility of the magnetization curve\,\cite{antoine}. The change in the shape of the J$_{\text{c}}$ curve is consistent with recrystallization of the material observed between 1000\,\textdegree C and 1200\,\textdegree C. Kneisel \textit{et al.} observed significant reduction in hysteresis following 800\,\textdegree C annealing for LG material with different RRR values\,\cite{ingot}. They connect the lower $\text{J}_\text{c}$ and $\text{F}_\text{p}$ in LG material with better flux expulsion and lower R$_\text{res}$ than in FG material\,\cite{ingot}. This corroborates our finding of decreased R$_\text{res}$ with improved flux expulsion after 1200\,\textdegree C annealing. We do expect the decrease in $\text{F}_\text{p,max}$ with increasing annealing temperature, because the dislocations that serve as pinning sites are removed as the grain size increases\,\cite{Hc2, Khanalnew}. $\text{F}_\text{p}$ depends on $\text{H}_{\text{c}2}$\,\cite{pinningforce}, and we consider how the pinning mechanisms change with measurement temperature and annealing temperature. We plot $\text{H}_{\text{c}2}$ versus the $\text{F}_\text{p,max}$ location at each temperature for each sample in Fig.\,\ref{fig:Hc2Fp}. 

We observe a correlation between $\text{H}_{\text{c}2}$ and the $\text{F}_\text{p,max}$ location. We perform a linear fit and plot on log-log axes to identify zones of different pinning behavior moving to the left (decreasing in h) with increasing annealing temperature. While this does not define a certain cutoff for improved flux expulsion, we do observe a definitive change in the dominant pinning mechanism, where points under the 1100\,\textdegree C linear fit line do not have a $\Delta \kappa$ contribution toward the $\text{F}_\text{p}$ in our 4\,K hysteresis loop. Points in this zone correlate with efficient flux expulsion in the cavity.

In SRF-grade niobium, grain boundaries do not usually contribute strong surface $\Delta \kappa$ pinning\,\cite{antoine}. However, the strength of this pinning depends on grain size, which corroborates our observation of grain growth and thus, decreased density of grain boundaries, alongside improved flux expulsion\,\cite{antoine}. While the grain boundaries themselves may not dominate pinning, they block the movement of dislocations\,\cite{martinasrf2019}. This can cause dislocation tangles and cells to form, which provide stronger pinning than isolated dislocations or grain boundaries separately\,\cite{martinasrf2019,antoine}. Dislocation tangles provide the most effective pinning in niobium cavities close to T$_\text{c}$, and are considered at the origin of flux trapping\,\cite{martinasrf2019,antoine}. Recrystallization through the movement of grain boundaries and dislocations  to relieve strain requires a higher temperature anneal in low RRR material\,\cite{Taleff:srf25}, which we see through the elimination of $\Delta \kappa$ pinning with annealing above 1100\,\textdegree C. The key features we isolate with the improvement in flux expulsion are a shift entirely toward \{111\} planes normal to the surface in EBSD measurements and a shift entirely away from $\Delta \kappa$ pinning centers in magnetometry measurements.

One could predict the flux expulsion efficiency of a material from a magnetization hysteresis loop by what zone the measurement lands in on the $\text{H}_{\text{c}2}$ versus $\text{F}_\text{p,max}$ location graph for whether a $\Delta \kappa$ contribution is present in $\text{F}_\text{p}$. By taking the EBSD measurements of an unknown sample, one could predict the required temperature to achieve flux expulsion by observing at what temperature the \{100\} planes disappear from the inverse pole figure and \{111\} becomes the preferred orientation.

A diagnostic for flux expulsion on a batch of niobium requires only sample studies. By cutting a sample for EBSD, the distribution of crystalline orientations can be understood. If the preference is not toward only \{111\}, higher temperature annealing is required. By cutting a cylinder for magnetometry measurements, a hysteresis loop can be taken to find the reduced field at $\text{F}_\text{p,max}$ to understand the dominant pinning mechanisms. If $\Delta \kappa$ pinning is dominant, higher temperature annealing is required. Neither of these measurements is destructive, so sequential annealing and measuring on the same samples could be performed if spare material is limited.

\section{Conclusion}
By coupling RF measurements on a low RRR cavity with materials characterization on samples made from the same niobium sheet, we identify material parameters that correlate with flux expulsion. We find that 1200\,\textdegree C annealing enables full flux expulsion in our low RRR cavity. The key changes we isolate with the improvement in flux expulsion between 1000\,\textdegree C and 1200\,\textdegree C are a shift entirely toward \{111\} planes normal to the surface in EBSD measurements and a shift entirely away from $\Delta \kappa$ pinning centers in magnetometry measurements. 

While this specific sheet is unique in its composition of impurities and defects for what temperature annealing is required to shift the preferred crystal orientation to \{111\} and remove the $\Delta \kappa$ pinning centers, the evolution of these parameters can give us a predictive model of how to improve flux expulsion in any material. For existing cavities with poor expulsion, sample studies could be performed to identify this temperature and minimize risk of degrading the mechanical strength of the cavity. In our low RRR cavity, it is promising that we can improve flux expulsion and decrease R$_\text{res}$ while maintaining its mechanical strength and low R$_\text{BCS}$, perhaps warranting another look at low RRR material for cost reduction. Understanding the required parameters for efficient flux expulsion allows us to discern what material is acceptable for cavity fabrication, and what processing is required for unacceptable material. Including these material parameters in vendor specifications would decrease the variability in flux expulsion properties between batches of material and allow for more concrete diagnostics for flux expulsion efficiency.

\begin{acknowledgments}
This manuscript has been authored by FermiForward Discovery Group, LLC under Contract No.\,89243024CSC000002 with the U.S. Department of Energy, Office of Science, Office of High Energy Physics. This work made use of the Jerome B. Cohen X-ray Diffraction Core Facility (RRID:SCR\_017866) supported by the MRSEC program of the National Science Foundation (DMR-2308691) at the Materials Research Center of Northwestern University. This work was supported by the University of Chicago.
\end{acknowledgments}

\section{Author Contributions}
K.H.: conceptualization, data curation, formal analysis, investigation, methodology, project management, visualization, writing - original draft. 
Z.S.: data curation, investigation, methodology, resources. 
W.D.-M.: data curation, investigation, resources. 
Y.-K.K.: conceptualization, funding acquisition, supervision, writing - review and editing.
D.B.: conceptualization, funding acquisition, methodology, supervision, validation, writing - review and editing.

\section{Data Availability Statement}
All data that support the findings of this study are included within the article and appendices. Raw data files can be provided upon reasonable request.

\section{Conflicts of Interest}
Authors declare no conflict of interest.

\section{AI Use Disclosure}
This work was completed entirely without the use of AI tools.

\appendix

\section{ToF-SIMS\label{supp:sims}}

\begin{figure}[h]
   \centering
   \includegraphics*[width=\columnwidth]{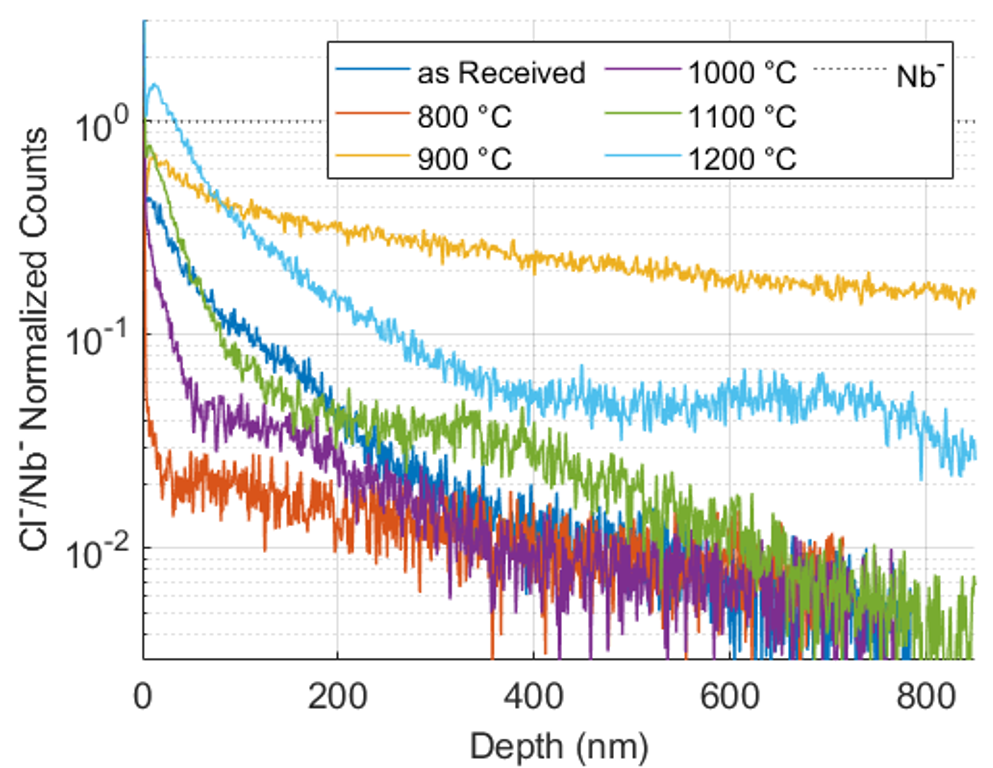}
   \caption{Concentration depth profiles for chlorine.\label{fig:Cl}}
\end{figure}

One anomaly we observe in Tof-SIMS is increased chlorine at the surface only on the 900\,\textdegree C-annealed sample, shown in Fig.\,\ref{fig:Cl}. 
This feature may be associated with contamination, but its effect on performance remains uncertain. We note that $\text{H}_{\text{c}1}$ after 900\,\textdegree\,C annealing is lower than the other samples. The increased chlorine at the surface may not explain the decreased $\text{H}_{\text{c}1}$, as surface treatments and annealing temperature are known to have little effect on first flux penetration\,\cite{ingot}.

\begin{figure}[h]
   \centering
   \includegraphics*[width=\columnwidth]{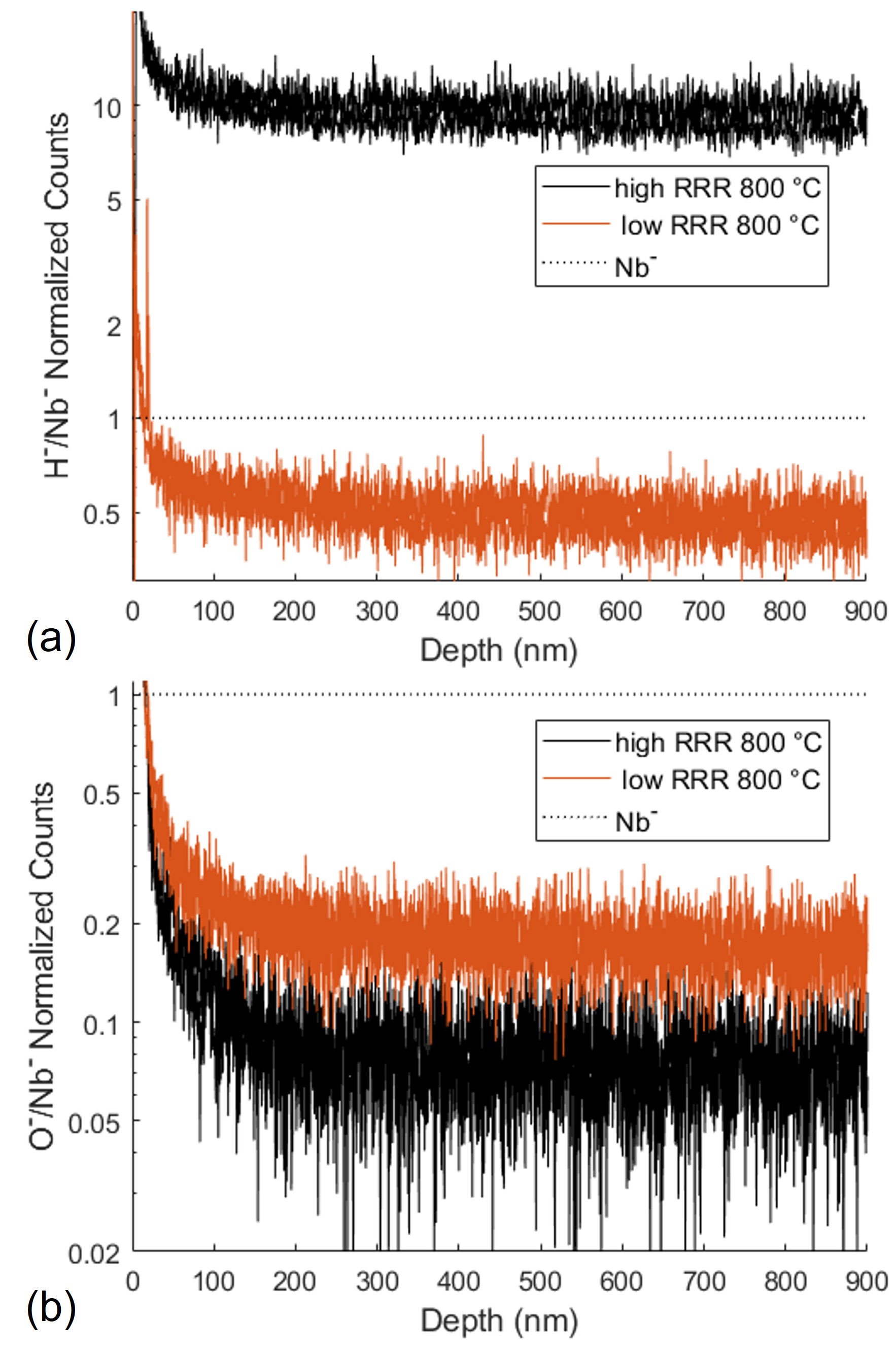}
   \caption{Normalized (to niobium signal) concentration depth profiles for (a)\,hydrogen and (b)\,oxygen after 800\,\textdegree C heat treatment. The profiles compare relative concentrations between low RRR and high RRR material and should not be compared with the other low RRR measurements.\label{fig:HandO}}
\end{figure}

We compare impurity depth profiles of the low RRR material with high RRR material to evaluate the effect of impurities versus defects on the RRR. In Fig.\,\ref{fig:HandO}, we plot the relative concentrations of oxygen and hydrogen in the low RRR and high RRR material after 800\,\textdegree C annealing, to best compare with our RF testing results. 
We observe the low RRR material has 2.26 times more oxygen than the high RRR material in the bulk, which we define as the ratio of the average relative concentrations at depths $>300$\,nm. The high RRR material has 19.17 times more hydrogen in the bulk. We note that the vacuum level during the low RRR measurements is $3.5\times10^{-10}$\,mbar for spot 1 and $2.7\times10^{-10}$\,mbar for spot 2, whereas the high RRR measurements had vacuum level $3\times10^{-10}$\,mbar for spot 1 and $2.6\times10^{-10}$\,mbar for spot 2. The ratios between low and high RRR are calculated from the average of both spots.  A higher vacuum level could lead to the counts for oxygen and hydrogen being slightly diminished from the small elevation in analysis pressure. However, the spot 1 and spot 2 measurements for each sample are overlaid in Fig.\,\ref{fig:HandO}, and the counts remain consistent from $3.5\times10^{-10}$\,mbar to $2.7\times10^{-10}$\,mbar and $3\times10^{-10}$\,mbar to $2.6\times10^{-10}$\,mbar, so the different vacuum levels have minimal effect on our measured counts. 

We want to understand what factor dominates the RRR in our low RRR material. Umezawa's calculation for RRR without tantalum, as no peaks are detected, is
\begin{equation}
   \frac{1}{\text{RRR}}=\frac{\text{O}}{5800}+\frac{\text{N}}{2273}+\frac{\text{H}}{16322}+\frac{\text{C}}{8911}+\frac{\text{other}}{1249},
\end{equation}
where O, N, H, and C are the absolute concentrations of oxygen, nitrogen, hydrogen, and carbon, respectively\,\cite{RRRcalc}. "Other" includes trace amounts of other impurities and defects in the lattice, such as vacancies, dislocations, and grain boundaries. Our N and C concentrations are below the noise limit in the bulk, so we mainly consider O, H, and "other", which we take as primarily defects. While we cannot solve for the defect contribution definitively without absolute concentrations, the relative concentrations can give us an idea of how much each impurity contributes to the RRR with different fractional contributions. Future studies could measure absolute concentrations to calculate the impurities' contributions to the RRR, but this lies outside the scope of work for this paper.

For high RRR\,$\sim$\,300 material, we assume defects are not a dominant factor of the RRR\,\cite{schulze}. With the low RRR\,=\,63 after 800\,\textdegree C annealing, the difference in RRR is a factor of 4.76. The larger H contribution in the high RRR material, combined with the factor of 2.26 difference in O, does not fully account for this difference in RRR. We conclude the defects are responsible for the rest of this difference, and thus have a significant effect on the RRR of the low RRR material. We observe impurity content remains stable, while defects are removed, and RRR is increased with annealing. We suggest the defects are the dominant factor toward the low RRR, instead of the impurities. The impurities could dominate the low R$_\text{BCS}$ of the low RRR material, but they do not dominate the RRR itself.

\section{X-ray Diffraction\label{supp:XRD}}

\begin{figure*}[!hbt]
    \centering
    \includegraphics*[width=\textwidth]{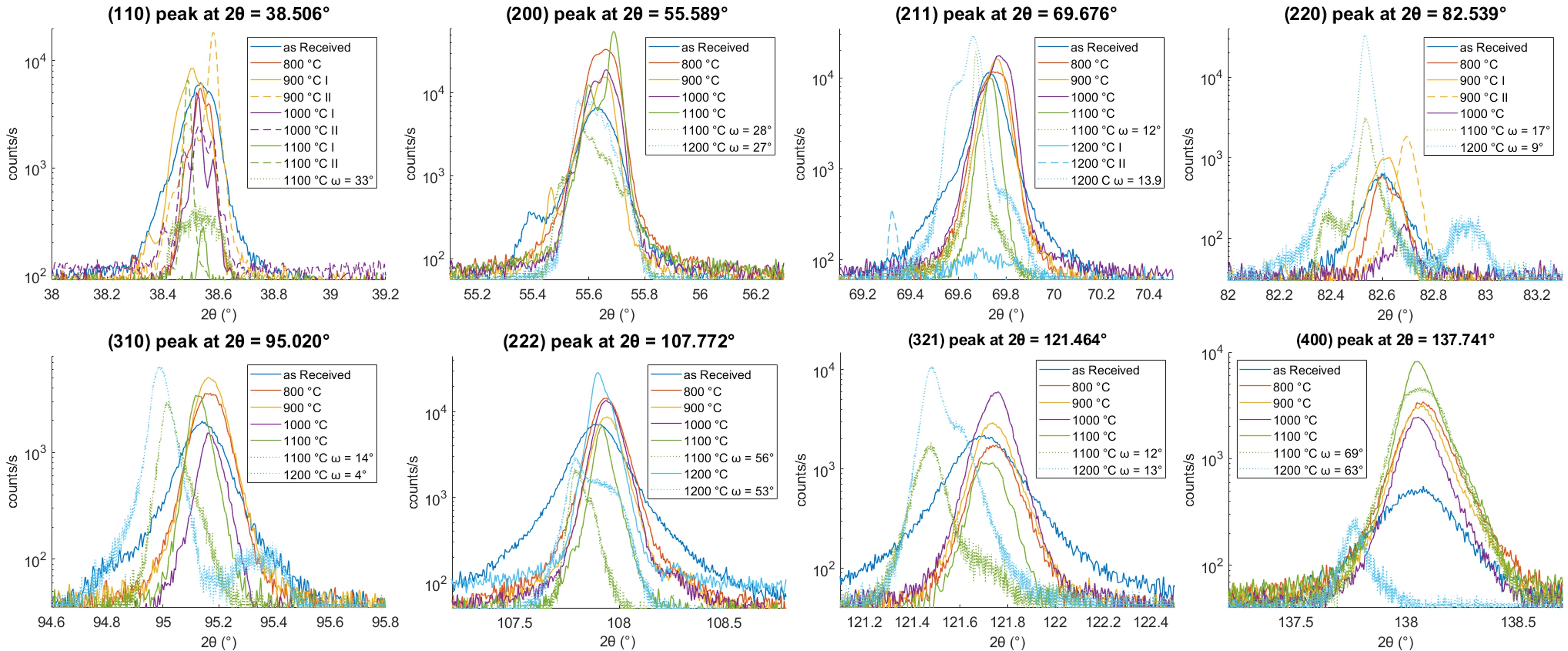}
    \caption{X-ray diffraction peaks on the samples with different heat treatments.\label{fig:xrd}}
\end{figure*}

All measured X-ray diffraction peaks are plotted in Fig.\,\ref{fig:xrd}. Measurements with a specific $\omega$ mentioned are rocking curves, which were required for many peaks of the 1100\,\textdegree C and 1200\,\textdegree C samples, because the grains were so large that signal was not always detected from all diffraction planes in a given measurement. The 1200\,\textdegree C sample only showed 2 of the peaks, (211) and (222), with the standard $2\theta/\omega$ measurement, and rocking curves were taken for all planes with success except for (110), where no signal was detected at any $\omega$. These plots also show the frequent splitting of the (110) peak, which made it difficult to define a singular 2$\theta$ or peak width for those measurements. Note that some measurements are marked as "I" and "II", because a re-scan of that sample produced a significantly different peak, so we include both. For calculation of 2$\theta$ and peak width of those peaks, we used a weighted average by the peak intensity to represent all measurements taken. 

Error bars for macrostrain $\epsilon_\text{macro}$ in Fig.\,\ref{fig:strain}a are calculated by propagating the uncertainty of $\theta$ as
\begin{equation}
    \sigma_\text{macro} = \frac{\text{a}}{2\text{a}_0} \frac{\sigma_{2\theta}}{\tan{\theta}},
    \label{eqn:macroerror}
\end{equation}
where $\sigma_{2\theta}$ is taken from the 95\% confidence intervals of the gaussian fits for the diffraction peaks, or the step width 0.0008\textdegree, whichever was larger.

Error bars for microstrain $\epsilon_\text{micro}$ in Fig.\,\ref{fig:strain}b are calculated by propagating the uncertainty of $\beta$ and $\theta$ as
\small
\begin{equation}
    \sigma_\text{micro} = \epsilon_\text{micro} \,\sqrt{\left( \frac{\text{FWHM}\,\sigma_\text{FWHM}}{\beta^2} \right)^2+\left( \frac{\sigma_{2\theta}}{\sin{(2\theta)}} \right)^2}, \label{eqn:microerror}
\end{equation}
\normalsize
where $\sigma_\text{FWHM}$ and $\sigma_{2\theta}$ were taken from the 95\% confidence intervals of the gaussian fits for the diffraction peaks, or the step width 0.0008\textdegree, whichever was larger. 

\section{Magnetometry\label{supp:PPMS}}

\begin{figure*}[!htb]
   \centering
   \includegraphics*[width=\textwidth]{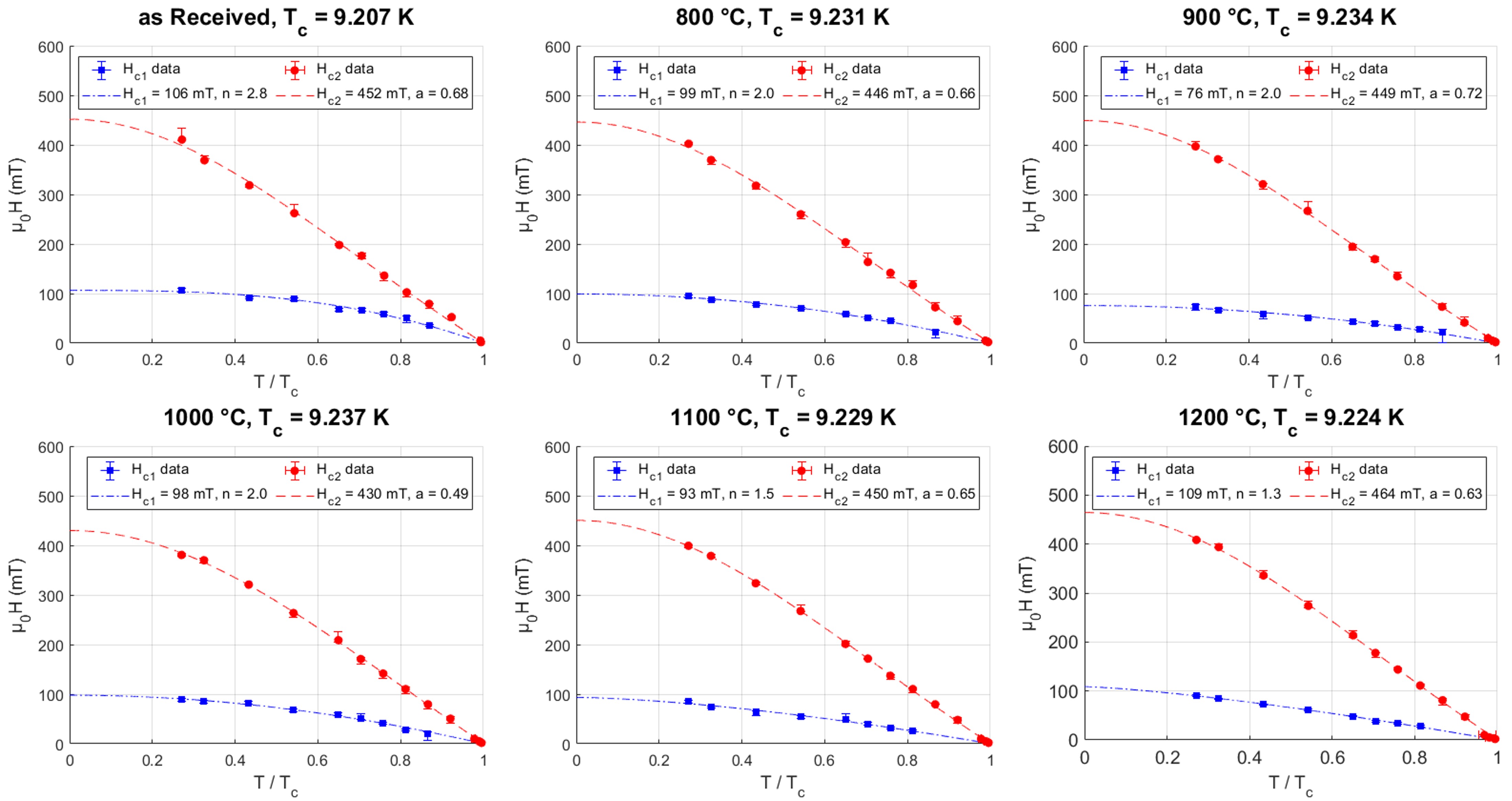}
   \caption{Measurements of critical fields and critical temperature after different heat treatments.\label{fig:critical}}
\end{figure*}

Fit graphs show $\text{H}_{\text{c}1}$ and $\text{H}_{\text{c}2}$ curves versus temperature as phase maps in Fig.\,\ref{fig:critical}.
We note that the lowest $a$\,=\,0.49 produces the lowest $\text{H}_{\text{c}2}$\,=\,430\,mT, so that could be an effect of allowing $a$ to vary. If one were to force this $a$ to be the average of the other samples, the $\text{H}_{\text{c}2}$ would be higher, but still be the lowest of all the samples, and the fit is worse, so we retain the variable fit.

\begin{figure*}[!htb]
   \centering
   \includegraphics*[width=\textwidth]{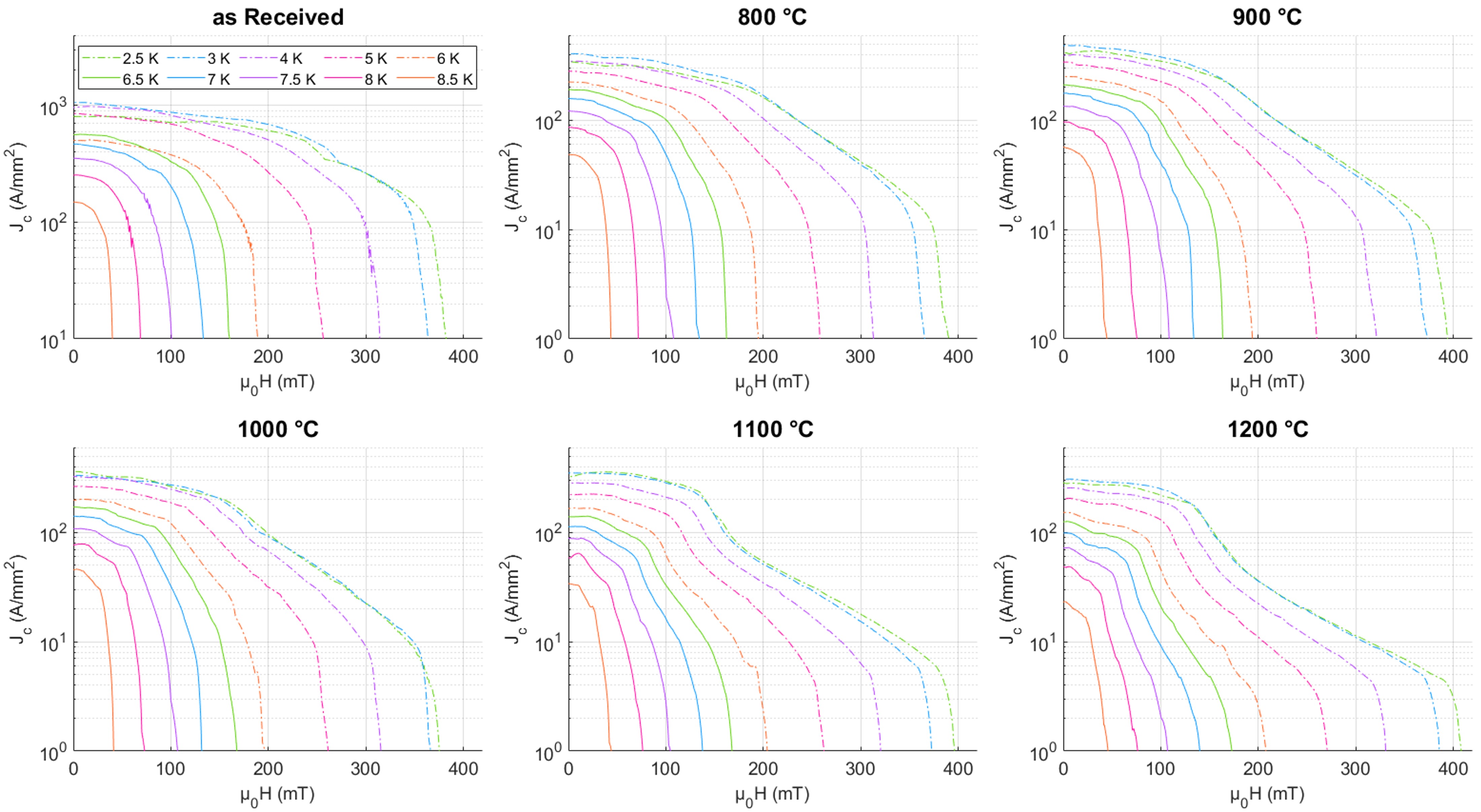}
   \caption{Critical current $\text{J}_\text{c}$ versus applied magnetic field after different heat treatments at different measurement temperatures. We note the scale on the y axis is the same for all samples except as received, since that one is much larger.\label{fig:Jc}}
\end{figure*}

\begin{figure*}[!htb]
   \centering
   \includegraphics*[width=\textwidth]{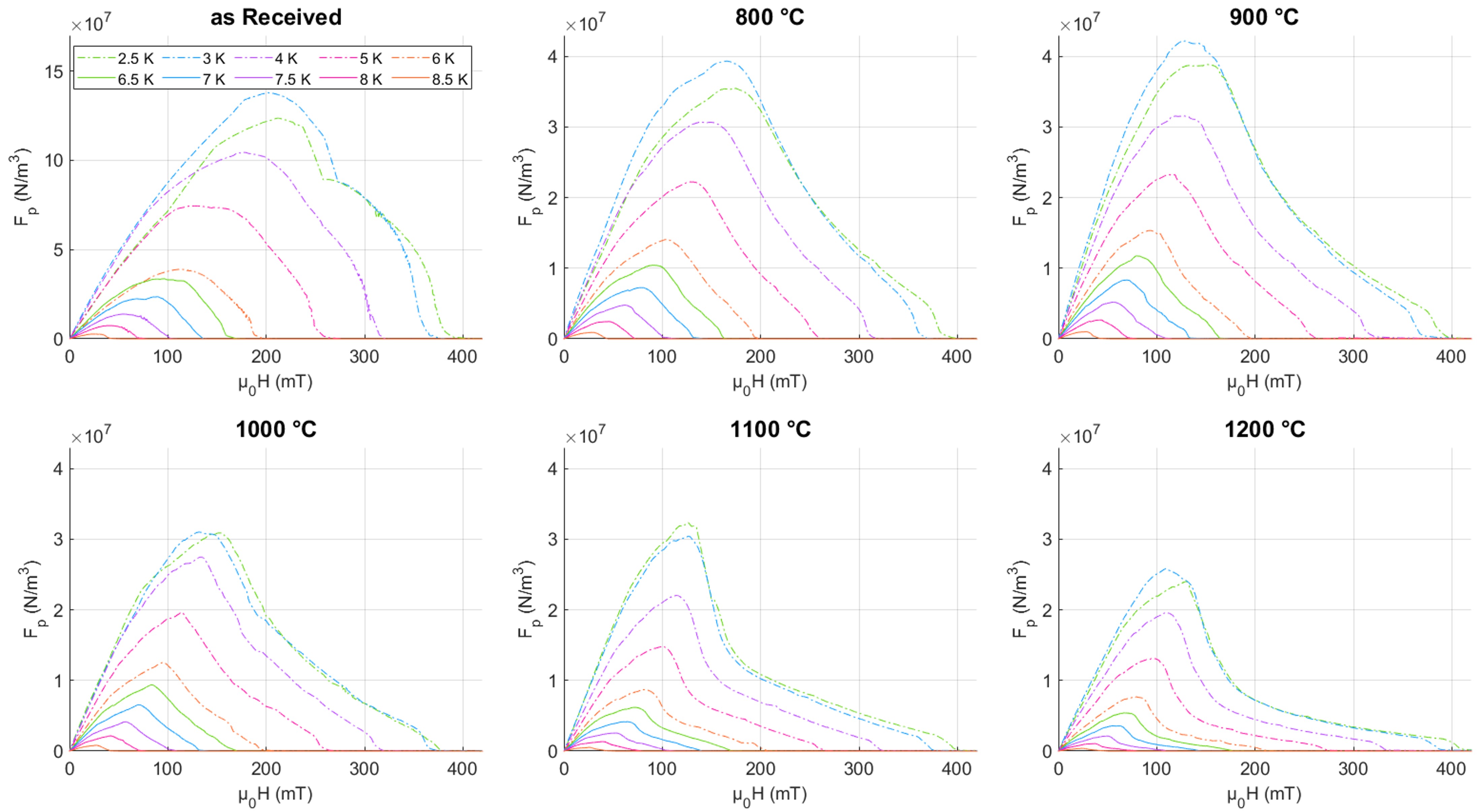}
   \caption{Pinning force $\text{F}_\text{p}$ versus applied magnetic field after different heat treatments at different measurement temperatures. We note the scale on the y axis is the same for all samples except as received, since that one is much larger.\label{fig:pinning}}
\end{figure*}

\begin{figure}[!htb]
   \centering
   \includegraphics*[width=\columnwidth]{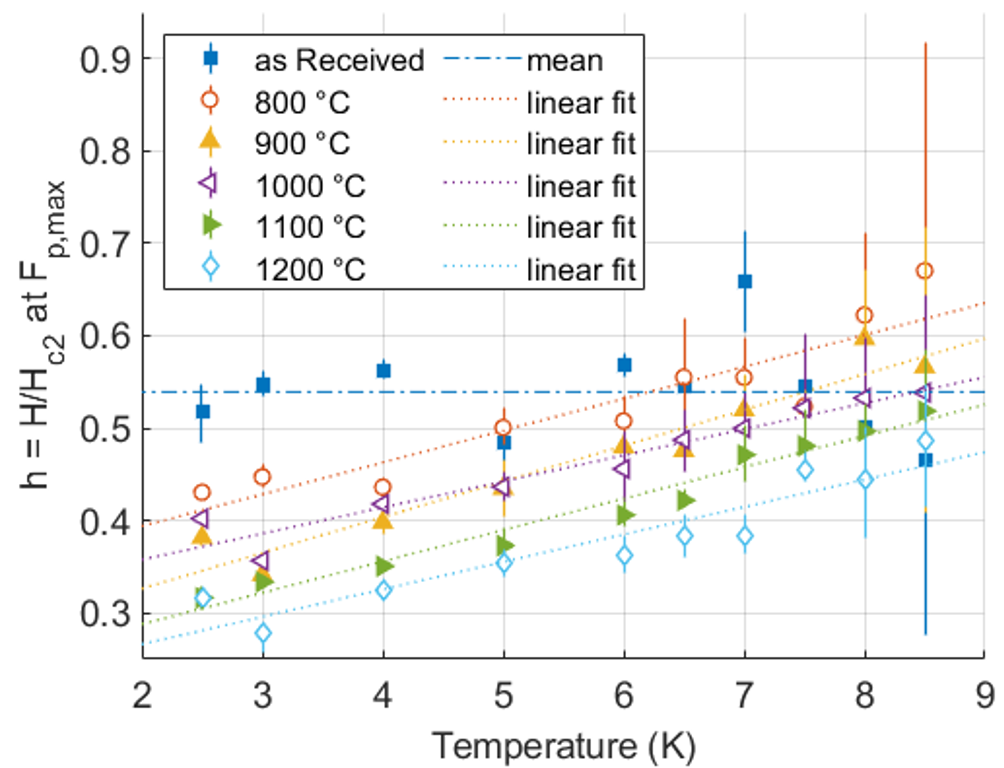}
   \caption{The reduced field (h = H/$\text{H}_{\text{c}2}$) at $\text{F}_\text{p,max}$ versus measurement temperature for different annealing temperatures.\label{fig:hvsT}}
\end{figure}

All critical current $\text{J}_\text{c}$ graphs are shown in Fig.\,\ref{fig:Jc}.
All pinning force $\text{F}_\text{p}$ graphs are shown in Fig.\,\ref{fig:pinning}.
In Fig.\,\ref{fig:hvsT}, we plot the reduced field (h = H/$\text{H}_{\text{c}2}$) at $\text{F}_\text{p,max}$ versus the measurement temperature for each sample. We observe that the $\text{F}_\text{p,max}$ location does change with measured temperature, disagreeing with literature\,\cite{pinningforce,Hc2}. The reduced field at $\text{F}_\text{p,max}$ increases with measurement temperature and decreases with annealing temperature. The pinning mechanism is dependent on the size of the pinning sites in relation to the coherence length and penetration depth, which are temperature dependent\,\cite{pinningforce}. When we measure at different temperatures, different pinning mechanisms are the dominating component. A shift in the location of the maximum toward a lower reduced field could suggest the pinning from normal conducting inclusions is stronger than from the microstructure, which is consistent with the expectation that the Ginzburg-Landau parameter is largest at low temperature\,\cite{pinningforce,Hc2}. 

\begin{figure}[!htb]
   \centering
   \includegraphics*[width=\columnwidth]{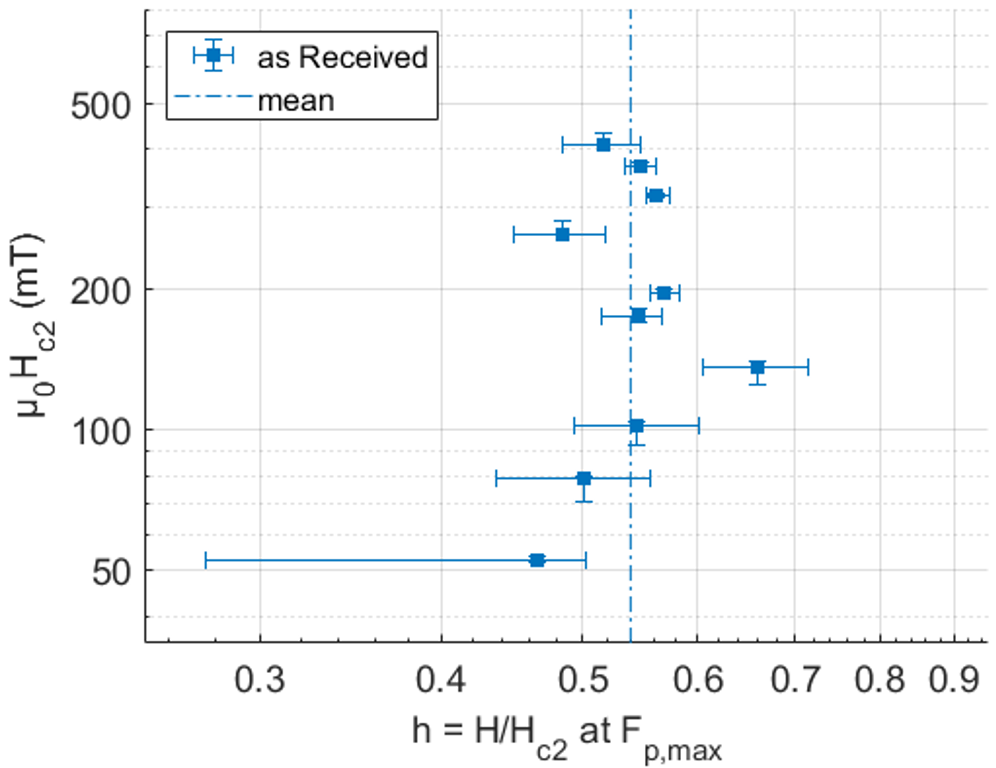}
   \caption{$\text{H}_{\text{c}2}$ versus reduced field (h = H/$\text{H}_{\text{c}2}$) at $\text{F}_\text{p,max}$ for the as received sample.\label{fig:hEP}}
\end{figure}

We plot $\text{H}_{\text{c}2}$ versus the $\text{F}_\text{p,max}$ location for the as received sample in Fig.\,\ref{fig:hEP} to improve readability of Fig.\,\ref{fig:Hc2Fp}. We do not observe a correlation between $\text{H}_{\text{c}2}$ and the $\text{F}_\text{p,max}$ location. There is significant scatter in the as received measurements in particular, but the peak locations, averaging h\,=\,0.54, suggest volume and surface $\Delta\kappa$ pinning are the dominant mechanisms, which is consistent the the disorder observed in the crystal lattice.

We calculate uncertainty for reduced field as
\begin{equation}
    \sigma_\text{h} = \text{h} \,\sqrt{\left( \frac{\sigma_{\text{H}_{\text{c}2}}}{\text{H}_{\text{c}2}} \right)^2 + \left( \frac{\sigma_{\text{H}}}{\text{H}} \right)^2}. \label{eqn:herror}
\end{equation}
This means we have large error bars close to $\text{T}_\text{c}$, where the values of H and $\text{H}_{\text{c}2}$ are at their smallest. 


\end{document}